\RequirePackage[T1]{fontenc}
\documentclass[12pt]{article}
\pdfoutput=1 
\usepackage[height=8.85in,width=6.45in]{geometry}

\usepackage[utf8]{inputenc}
\usepackage{amsmath}
\usepackage{amssymb}
\usepackage{mathtools}
\numberwithin{equation}{section}
\usepackage{slashed}
\usepackage{braket}
\usepackage[svgnames]{xcolor}
\usepackage[colorlinks,linktocpage=true,citecolor=DarkGreen,linkcolor=FireBrick]{hyperref}
\usepackage{cite}
\usepackage{graphicx}
\usepackage{tikz}
\usepackage{tikz-cd}
\usepackage{times}
\usepackage[scaled]{couriers}
\usepackage{bm}
\usepackage{subfig}
\usepackage{mathrsfs}
\usepackage{amsthm}
\usepackage{booktabs}

\usepackage{xcolor}
\usepackage{mdframed}

\def\mpl{M_{\rm pl}}

\usepackage{slashed}

\def\beq#1\eeq{\begin{align}#1\end{align}}

\newcommand{\lmk}{\left(} 
\newcommand{\rmk}{\right)}
\newcommand{\lkk}{\left[} 
\newcommand{\rkk}{\right]}

\newcommand{\eq}[1]{Eq.~(\ref{#1})}

\begin{document}

\begin{titlepage}

\begin{flushright}
TU-1336
\end{flushright}

\vskip 3cm

\begin{center}

{\Large \bfseries 
Thermalization after Runaway Phase Transitions: 
\\ \vspace{0.4cm}
Implications for Gravitational Waves and Dark Matter
}

\vskip 1cm

Masaki~Yamada

\vskip 1cm

\begin{tabular}{ll}
Department of Physics, Tohoku University, Sendai 980-8578, Japan
\end{tabular}

\vskip 1cm

\end{center}

\noindent
Collisions of runaway bubbles in a first-order phase transition produce highly energetic quanta of the scalar field.
The subsequent transport and thermalization of these quanta govern the redistribution and dissipation of energy.
In this paper, we derive the scalar particle spectrum at the completion of the phase transition from the statistical properties of bubble nucleation, growth, and collisions.
We then follow the evolution of the particle spectrum and the temperature of the thermal bath, accounting for cosmic expansion and the Landau--Pomeranchuk--Migdal (LPM) effect on particle splittings.
We compare sudden and smooth damping of the anisotropic stress and find that the source lifetime primarily affects the low-frequency gravitational-wave (GW) spectrum.
We also estimate the nonthermal production of weakly interacting massive particle (WIMP) dark matter (DM) through scatterings between cascade particles and the thermal bath.
\end{titlepage}

\setcounter{tocdepth}{2}

\newpage

\tableofcontents
\clearpage

\section{Introduction}
\label{sec:introduction}

Cosmological first-order phase transitions can probe physics beyond the Standard Model at temperatures beyond the energy reach of accelerator experiments.
As the Universe cools, bubbles of the true vacuum nucleate and expand, and their collisions generate gravitational waves (GWs)~\cite{Witten:1984rs,Kosowsky:1991ua}.
The released energy can also source GWs through fluid motion~\cite{Hogan:1986dsh,Kamionkowski:1993fg,Hindmarsh:2013xza,Lewicki:2022pdb} and anisotropic propagation of particles produced in collisions~\cite{Inomata:2024rkt}.
The relative importance of these sources depends on how the energy is partitioned between the walls and the surrounding medium~\cite{Ellis:2019oqb}.
Relativistic walls can also produce energetic particle populations whose collisions generate heavy dark matter (DM)~\cite{Baldes:2023cih,Baldes:2024wuz}.

The energy stored in the walls at collision depends on their acceleration and on friction from the plasma.
Radiative symmetry breaking can yield strongly supercooled transitions~\cite{Jinno:2016knw}, in which walls can attain large Lorentz factors.
While plasma friction can limit the wall Lorentz factor~\cite{Bodeker:2017cim}, sufficiently weak friction allows the wall to continue accelerating until collision, realizing the runaway regime~\cite{Bodeker:2009qy}.
We focus on runaway walls that reach ultrarelativistic speeds before collision.
Lorentz contraction makes their thickness small compared with the bubble radius, motivating a thin-wall description of the GW source~\cite{Kosowsky:1991ua}.

The duration of the wall-derived GW source depends on what happens to the wall energy after collision.
The envelope approximation removes each wall segment from the source at its first collision~\cite{Kosowsky:1992vn}.
In the bulk-flow approximation and related treatments beyond the envelope, energy continues to propagate after collision and sustains the source~\cite{Konstandin:2017sat,Jinno:2017fby}.
Numerical and analytical studies have calculated spectra in these limits~\cite{Huber:2008hg,Jinno:2016vai,Jinno:2017fby}, and field simulations have investigated the post-collision source in scalar and gauge theories~\cite{Cutting:2018tjt,Lewicki:2020jiv,Lewicki:2020azd}.
A microscopic description of energy loss can help determine how long the directed stress persists between these limits.

During their initial overlap, ultrarelativistic walls can approximately pass through one another~\cite{Easther:2009ft,Giblin:2010bd}.
Wall collisions can produce outgoing scalar waves~\cite{Watkins:1991zt,Falkowski:2012fb}.
In the approximately linear regime around the true vacuum,
these waves can be described in terms of scalar quanta~\cite{Baldes:2024wuz,Mansour:2026sdx,Strumia:2026uvz}.%
\footnote{
Direct production of particles of other fields coupled to $\phi$
by the spacetime-dependent scalar background has also been studied in Refs.~\cite{Watkins:1991zt,Falkowski:2012fb,Mansour:2023fwj}.
}
The modes carrying most of the wall energy have momenta of order the inverse Lorentz-contracted wall thickness, which can greatly exceed the bath temperature~\cite{Baldes:2024wuz,Ghoshal:2026pew}.%
\footnote{
Field simulations found decreases in the peak scalar gradient energy density~\cite{Lewicki:2020jiv} and the peak longitudinal stress~\cite{Lewicki:2020azd} after collision.
However, a decrease in the peak does not necessarily imply a loss of the energy carried by the relativistic pulse, since the pulse can broaden during propagation. 
Ref.~\cite{Strumia:2026uvz} argued that classical post-collision evolution leads to negligible energy loss from the relativistic pulse in the ultrarelativistic limit.
}

As emphasized in Ref.~\cite{Strumia:2026uvz}, medium-induced splittings can play a central role in the energy loss of these particles.
The underlying physics is closely related to that governing the thermalization of energetic inflaton decay products during cosmological reheating~\cite{Harigaya:2013vwa,Harigaya:2014waa,Mukaida:2015ria,Drees:2021lbm,Drees:2022vvn,Mukaida:2022bbo,Mukaida:2024jiz,Mukaida:2026bdh} and the energy loss of energetic particles in high-energy nuclear physics~\cite{Baier:1996kr,Zakharov:1996fv,Arnold:2002ja,Arnold:2002zm,Blaizot:2013hx,Kurkela:2014tea}.
For a gauge-singlet scalar with a Yukawa coupling to charged fermions, soft scatterings mediated by $t$-channel gauge exchange can induce scalar conversion into fermions and the subsequent gauge cascade.
When multiple soft scatterings occur within the formation time of a splitting, the corresponding splitting amplitudes interfere coherently.
The resulting Landau--Pomeranchuk--Migdal (LPM) effect suppresses the in-medium splitting rates relative to the incoherent single-scattering approximation~\cite{Landau:1953um,Landau:1953gr,Migdal:1956tc}.
Through successive splittings, energetic particles degrade their energies and eventually deposit their energy into the thermal bath.%
\footnote{
LPM-suppressed splittings also govern the thermalization of energetic Hawking radiation and the formation of hot regions around small primordial black holes~\cite{He:2022wwy,He:2024wvt}.
}

Motivated by the energy-loss mechanisms identified in Ref.~\cite{Strumia:2026uvz}, we investigate in detail the thermalization of energetic particles originating from ultrarelativistic bubble walls.
We first derive their energy spectrum at the completion of the phase transition by treating bubble nucleation, growth, and collisions statistically.
Using this spectrum as the initial condition, we then follow the subsequent thermalization process in the regime where it takes much longer than the duration of the phase transition.
We assume that the Yukawa coupling is sufficiently small and gauge interactions sufficiently fast that the charged daughters undergo a rapid cascade after the initial scalar conversion.
Under this hierarchy, we determine the quasi-stationary distributions of fermions and gauge bosons, the energy loss of the scalar population, and the temperature evolution of the background bath.
We follow angle-averaged distributions and include cosmic expansion throughout this evolution, allowing the thermalization time to exceed the Hubble time.%
\footnote{
The effects of cosmic expansion on GWs from bubble collisions have been studied in Refs.~\cite{Zhong:2021hgo,Yamada:2025hfs,Yamada:2025cfr,Lewicki:2025hxg}.
}

The resulting distributions allow us to estimate nonthermal production of weakly interacting massive particle (WIMP) DM through scattering between energetic cascade particles and the thermal bath, as previously studied during reheating~\cite{Harigaya:2014waa,Mukaida:2022bbo}.
This provides an additional contribution to DM production beyond that from high-energy scattering between particles in the incoming walls or particle shells~\cite{Baldes:2023cih,Ghoshal:2026pew}.
Our analysis of thermalization also provides the energy-transfer history needed to estimate the lifetime of the GW source. 
Since high-energy splittings are nearly collinear, the daughters largely retain their parents' directions, and the anisotropic stress inherited from the bubble walls can persist until the cascade reaches the thermal scale and loses its directional information~\cite{Strumia:2026uvz}.
In the regime considered here, the charged cascade proceeds rapidly after scalar conversion, so the initial Yukawa-induced splitting is the bottleneck.
The loss of scalar energy therefore supplies an approximate time dependence for the decay of the wall-derived anisotropic stress.
We use this information in a phenomenological calculation of the GW spectrum, comparing abrupt shutdown with smooth damping proportional to the residual nonthermal energy.

The paper is organized as follows.
Section~\ref{sec:setup} specifies the transition and the particle description of the walls.
Section~\ref{sec:collision-spectrum} derives the initial scalar spectrum and applies the result to exponential nucleation in initially vacuum-dominated and radiation-dominated backgrounds as examples.
Section~\ref{sec:hard-scattering-estimates} follows the conversion of the scalars into a charged cascade and determines the temperature evolution.
Sections~\ref{sec:dark-matter} and \ref{sec:phenomenological-gw} apply these results to DM production and the GW spectrum, respectively.
Section~\ref{sec:conclusion} presents our conclusions and discussion.

\section{Overall picture of phase transition and thermalization}
\label{sec:setup}

We consider a cosmological first-order phase transition in which expanding bubbles reach ultrarelativistic velocities before their first collisions.
In this section, we specify the nucleation and expansion histories and then distinguish completion of the vacuum transition from dissipation of the collided walls and thermalization of their energy. 
This section outlines the dynamics of the phase transition and subsequent thermalization and specifies the parameters used in the following sections.

\subsection{Cosmological background}
\label{sec:background}

We adopt the spatially flat Friedmann-Lema\^itre-Robertson-Walker (FLRW) metric,
\begin{align}
 ds^2 &= a^2(\tau)\left[-d\tau^2+ \delta_{ij} dx^i dx^j\right],
 \label{eq:metric}\\
 dt &= a(\tau)d\tau.
\end{align}
Here $a$ is the scale factor, $x^i$ are comoving spatial coordinates, and $t$ and $\tau$ are physical and conformal time, respectively.
A prime on a function of $\tau$ denotes $d/d\tau$. 
The physical and conformal Hubble parameters are defined by 
\begin{align}
 H\equiv\frac{1}{a}\frac{da}{dt},\qquad
 \widetilde H\equiv\frac{a'}{a}=aH. 
 \label{eq:hubble}
\end{align}
We use a tilde for quantities rescaled to comoving volume, comoving energy, or conformal time.
Throughout this paper, we assume that cosmic expansion is determined by the total mean energy density $\rho_{\mathrm{tot}}$ through the Friedmann equation,
\begin{align}
 H^2=\frac{\rho_{\mathrm{tot}}}{3\mpl^2}.
 \label{eq:friedmann}
\end{align}
Here $\mpl\equiv(8\pi G)^{-1/2}$ is the reduced Planck scale and $G$ is Newton's constant. 
The total energy density $\rho_{\rm tot}$ includes the false vacuum potential, the bubble walls, the equilibrated bath of density $\rho_{\mathrm{b}}$, and the nonthermal particles of density $\rho_{\mathrm{nt}}$.

When an internally equilibrated plasma is present in the transition sector, we denote its temperature by $T_{\mathrm{b}}(t)$.
Its energy density is
\begin{align}
 \rho_{\mathrm{b}}(t)=\frac{\pi^2}{30}g_*T_{\mathrm{b}}^4(t)
 \equiv c_rT_{\mathrm{b}}^4(t),
 \label{eq:bath-density}
\end{align}
where $g_*$ is the effective number of relativistic degrees of freedom, and $c_r\equiv\pi^2g_*/30$.
The background temperature $T_{\mathrm{b}}(t)$ refers only to the equilibrated component, not to the total energy of the hard particles and plasma. 
Section~\ref{sec:hard-scattering-estimates} initially leaves the transverse diffusion coefficient $\widehat q_{\mathrm{el}}$ unspecified and then specializes to bath-dominated diffusion in Sec.~\ref{sec:hard-conformal-clock}.

We consider a transition driven by a real scalar field $\phi$.
In the runaway regime considered here, we approximate the pressure driving the wall by a constant false-to-true vacuum energy difference $\rho_0>0$. 
The vacuum energy difference drives bubble expansion, transferring energy to the bubble walls. 
We denote the mean energy density of the bubble walls by $\rho_{\mathrm{bubble}}$. 
Ultrarelativistic walls have an averaged pressure $\rho_{\mathrm{bubble}}/3$, so expansion gives the dilution term $4H\rho_{\mathrm{bubble}}$ in their energy balance~\cite{Mansour:2026sdx}.
The high-energy particles produced in bubble collisions collectively contribute an energy density $\rho_{\mathrm{nt}}$.
Successive splittings produce progressively softer daughter particles, which thermalize once their energies become comparable to the bath temperature.
Their energy is then included in $\rho_{\mathrm{b}}$, which evolves through both energy deposition and cosmological redshift. 
The relativistic energy density is $\rho_{\rm rel} = \rho_{\mathrm{bubble}} + \rho_{\mathrm{nt}} + \rho_{\mathrm{b}}$.

When the false vacuum initially dominates, its conversion into ultrarelativistic walls and particles changes the expansion.
The Friedmann equation and the summed energy balances give the background equations
\begin{align}
 H^2&=\frac{\rho_0P_1+\rho_{\mathrm{rel}}}{3\mpl^2},
 \label{eq:vacuum-background-friedmann}\\
 \dot\rho_{\mathrm{rel}}+4H\rho_{\mathrm{rel}}
 &=-\rho_0\dot P_1,
 \label{eq:vacuum-background-transfer}
\end{align}
where $P_1$ is the fraction of space remaining in the false vacuum, whose nucleation-statistical expression is given below.

We denote by $\Gamma(\tau)$ the bubble nucleation rate per unit physical volume of false vacuum and per unit physical time.
The corresponding rate per comoving volume and conformal time is denoted as 
\begin{align}
 \widetilde\Gamma(\tau)\equiv a^4(\tau)\Gamma(\tau).
 \label{eq:gammatilde}
\end{align}
The false-vacuum survival probability is then given by 
\begin{align}
 P_1(\tau)&=e^{-I_1(\tau)},
 \label{eq:P1}\\
 I_1(\tau)&=\frac{4\pi}{3}\int_{\tau_i}^{\tau}d\tau_n\,
 \widetilde\Gamma(\tau_n)(\tau-\tau_n)^3.
 \label{eq:I1}
\end{align}
The time $\tau_i$ marks the start of nucleation, and $\tau_n$ is the conformal nucleation time of a candidate bubble.
The Poisson mean $I_1(\tau)$ counts nucleation candidates in the region from which a bubble could reach the point by $\tau$.
The spatially averaged false-vacuum energy density, measured relative to the true vacuum, is $\rho_0P_1$.

Following Ref.~\cite{Yamada:2025cfr}, we define a characteristic collision time $\tau_*$ and an inverse duration of the phase transition $\beta$ as
\begin{align}
 I_1(\tau_*)&=1,\qquad a_*\equiv a(\tau_*),
 \label{eq:collision-epoch}\\
 \widetilde\beta&\equiv-\left.\frac{d\ln P_1}{d\tau}\right|_{\tau_*}
 =I_1'(\tau_*),\qquad
 \beta\equiv\frac{\widetilde\beta}{a_*}.
 \label{eq:beta}
\end{align}
This definition characterizes the duration of the phase transition
even when cosmic expansion is non-negligible.
We also write $H_*=H(\tau_*)$ and $\widetilde H_*=a_*H_*$.
The ratio $\beta/H_* = \widetilde\beta/\widetilde H_*$ measures the rapidity of the transition relative to cosmic expansion.
For an exponential nucleation rate extending into the distant past and negligible cosmic expansion, $I_1\propto\Gamma$ and $\beta$ reduces to the conventional inverse duration $d\ln\Gamma/dt$.

We introduce a small tolerance $\epsilon_{\mathrm{fv}}$ ($\ll 1$) and define $\tau_{\rm end}$ as the time for the completion of the phase transition via 
\begin{align}
 P_1(\tau_{\mathrm{end}})=\epsilon_{\mathrm{fv}}. 
 \label{eq:transition-end}
\end{align}
We write $t_{\mathrm{end}}\equiv t(\tau_{\mathrm{end}})$, $a_{\mathrm{end}}\equiv a(\tau_{\mathrm{end}})$, and $H_{\mathrm{end}}\equiv H(\tau_{\mathrm{end}})$.
We assume that the physical false-vacuum volume, proportional to $P_1 a^3$, decreases during the final stage, as required for the completion of the phase transition~\cite{Megevand:2016lpr,Ellis:2018mja}.

\subsection{Runaway bubble walls}
\label{sec:runnaway}

For a wall nucleated at $(\tau_n,\boldsymbol x_n)$, where $\boldsymbol x_n$ is its comoving center, the comoving and physical radii are
\begin{align}
 r_B(\tau;\tau_n)&\simeq\tau-\tau_n,\qquad
 R_B(\tau;\tau_n)=a(\tau)r_B(\tau;\tau_n).
 \label{eq:bubble-radius}
\end{align}
Here and below, the initial radius is neglected compared with the collision radius.
The subscript $B$ denotes bubble-wall quantities.
We use the wall speed $v_B\simeq1$ for the geometry while retaining the finite Lorentz factor $\gamma_B=(1-v_B^2)^{-1/2}$ in the wall energy.
Denoting $\sigma_0$ as its rest-frame surface energy density, the local wall energy per unit physical area is $\sigma_B=\gamma_B\sigma_0$.

We consider the runaway regime, where friction does not establish a terminal Lorentz factor before the first collision.
Neglecting frictional energy loss, 
energy conservation gives
\begin{align}
 \gamma_B(\tau,\tau_n)\simeq{}&
 \frac{\rho_0}{\sigma_0a^3(\tau)r_B^2(\tau;\tau_n)} \int_{\tau_n}^{\tau}d\tau'\,
 a^4(\tau')r_B^2(\tau';\tau_n),
 \label{eq:gamma-general}
\end{align}
for constant $\rho_0$ and $\sigma_0$. 
For the case with negligible cosmic expansion (or $a(t)=1$), this gives $\gamma_B=\rho_0R_B/(3\sigma_0)$.

\subsection{Particle description of collided walls}
\label{sec:collision-products}

We focus on collisions in which the overlap region relaxes back to the true vacuum.%
\footnote{
The field can depart from the superposed wall profiles after the initial free passage~\cite{Ahlqvist:2013whn}.
For some potentials, the collision region becomes trapped in the false vacuum~\cite{Jinno:2019bxw}.
In this paper, we exclude collisions that restore the false vacuum or produce stable defects. 
}
Following Refs.~\cite{Baldes:2024wuz,Strumia:2026uvz}, we describe the outgoing scalar waves as pulses of energetic scalar quanta.
To understand how the energetic quanta subsequently thermalize, we first determine their energy spectrum after the first collision.

We assume free passage during overlap, approximating the field by the linear superposition of the incoming wall profiles~\cite{Giblin:2010bd}.
We then approximate the evolution by a free massive scalar about the true vacuum~\cite{Falkowski:2012fb,Baldes:2024wuz,Strumia:2026uvz}.
We neglect bubble curvature and cosmic expansion during overlap and take the relativistic limit for the scalar quanta.

For a wall colliding with Lorentz factor $\gamma$, Lorentz contraction gives a characteristic hard scale 
\begin{align}
 E_\gamma \equiv\frac{\gamma}{\ell_0}.
 \label{eq:hard-scale}
\end{align}
Here $\ell_0$ is the proper wall thickness measured in its rest frame.
The collision geometry and wall profile determine how energy is distributed around this typical energy scale.
We define the fraction of collision energy per logarithmic interval of the physical energy $E$ at fixed $\gamma$ as a dimensionless kernel $K(E;\gamma)$. 
It is nonnegative and satisfies
\begin{align}
 \int d\ln E\,K(E;\gamma)=1.
 \label{eq:kernel-normalization}
\end{align}

For the example used in App.~\ref{app:conversion-kernel}, an incident wall has the rest-frame profile
\begin{align}
 \phi_B(s)=\frac{\Delta\phi}{2}\left[1+\tanh(s/\ell_0)\right],
 \qquad \ell_0=\frac{2}{m},
\end{align}
where $s$ is the signed proper distance normal to the wall, $\Delta\phi$ is the field difference between the vacua, and $m$ is the scalar mass about the true vacuum at $\phi=0$. 
We first consider identical head-on walls in a local inertial frame in which their speeds are equal.
Unequal boosts and oblique incidence are treated in Sec.~\ref{app:kernel-oblique}.
The time $\hat t$ is the local physical time in this frame, with $\hat t=0$ at complete overlap, and $z$ is the physical coordinate along the collision axis.
The wall speed is $v=(1-\gamma^{-2})^{1/2}$, and the contracted wall thickness is $\ell=\ell_0/\gamma$.
When the two bubbles collide and their scalar profiles overlap completely, the fields cancel and their time derivatives add, giving%
\footnote{
For a complex gauge singlet with a spontaneously broken global $U(1)$, free passage between bubbles of different phases leaves both field velocities and spatial gradients.
Their combined energy gives the same leading hard spectrum in Eq.~(\ref{eq:kernel-leading-result}) for the same wall profile.
The extension $\mathcal L_Y=-yS\bar\psi_L\psi_R+\mathrm{h.c.}$, with $S=(v_\Phi+r+iG)/\sqrt2$ and vacuum amplitude $v_\Phi$, gives equal-magnitude Yukawa couplings for the radial mode $r$ and the Nambu--Goldstone mode $G$.
Their LPM rates coincide with Eq.~(\ref{eq:setup-lpm-rates}) when the effective quasiparticle masses are much smaller than $(E\widehat q_{\mathrm{el}})^{1/4}$~\cite{Strumia:2026uvz}.
At fixed total scalar energy and bath content, and under our assumption of negligible scalar self-interactions, the equations for thermalization and subsequent observables therefore apply to the sum of radial and Nambu--Goldstone modes.
The scalar occupation averaged over the two modes then has two real degrees of freedom in the number-density relation.
}
\begin{align}
 \phi(0,z)&=0,
 \nonumber\\
 \partial_{\hat t}\phi(0,z)
 &=-\frac{\Delta\phi v}{\ell \operatorname{cosh}^2(z/\ell)} .
 \label{eq:kernel-initial-kick}
\end{align}
The field-velocity profile $\partial_{\hat t}\phi$ determines the outgoing waves, and its Fourier transform determines the spectrum of energetic quanta. 
Its kinetic energy per transverse area is $\sigma_{\mathrm{coll}}\simeq2\gamma\sigma_0$ in the ultrarelativistic limit.

For this profile, $E_\gamma=m\gamma/2$ and $\sigma_0=(\Delta\phi)^2/(3\ell_0)$.
With $x=E/E_\gamma$, App.~\ref{app:conversion-kernel} gives the ultrarelativistic, high-momentum kernel at leading order
\begin{align}
 K^{(\mathrm{LO})}(E;\gamma)
 &=\frac{1}{\sigma_{\mathrm{coll}}}\frac{d\sigma_{\mathrm{coll}}}{d\ln E}
 =\frac{3x}{\pi}\left[\frac{\pi x/2}{\sinh(\pi x/2)}\right]^2
 \nonumber\\
 &\simeq\begin{cases}
 3x/\pi,&m/E_\gamma\ll x\ll1,\\
 3\pi x^3 e^{-\pi x},&x\gg1.
 \end{cases}
 \label{eq:kernel-leading-result}
\end{align}
The same leading spectral shape follows by converting the incident tanh-wall number spectrum to energy per logarithmic interval~\cite{Ghoshal:2026pew}.
For fixed wall parameters, the leading kernel has no explicit collision-time dependence.
The energy fraction per unit $E$, given by $K^{(\mathrm{LO})}/E$, is approximately flat for $m\ll E\ll E_\gamma$ and falls smoothly at high energy.
Sec.~\ref{app:kernel-oblique} extends the result to unequal boosts and oblique collisions. 
At leading order, free passage allows the spectrum to be written as the energy-weighted sum of the two incident-wall contributions, justifying the single-wall kernel in Eq.~(\ref{eq:scalar-injection-rate}).

The kernel determines the scalar particle spectrum for each collision. 
Since the kernel depends on the wall Lorentz factor or bubble size at collision, the spectrum averaged over the Universe at the end of the phase transition depends on the full collision history. 
We calculate this spectrum in Sec.~\ref{sec:collision-spectrum}.

\subsection{Thermalization via splitting}
\label{sec:thermal-energy-balance}

Given the spectrum of high-energy scalar particles, we ask how and when they transfer their energy to the thermal bath. 
The transfer is governed by the interactions of the scalar quanta and their daughters. 
We first specify the interactions of the relevant fields.

Throughout this paper, we take the wall scalar to be a gauge singlet with a Yukawa interaction
\begin{align}
 \mathcal L_{\mathrm{int}}=-\frac{y}{\sqrt2}\phi\bar\psi\psi.
 \label{eq:yukawa-interaction}
\end{align}
The dimensionless constant $y$ is the Yukawa coupling. 
We assume that the fermions participate in gauge interactions with a fine-structure constant $\alpha_g$.
The wall spectrum initially describes neutral scalar quanta, which convert into charged fermions that subsequently undergo a gauge cascade.
We consider energies and temperatures for which the relevant charged bath particles remain relativistic.

We assume that the injected hard particles satisfy $E\gg T_{\mathrm{b}},m$.
In this regime, energy loss proceeds mainly through splittings into daughters of comparable energies.
In a nearly collinear splitting, the amplitudes associated with successive soft scatterings interfere during daughter formation.
This interference is known as the LPM effect~\cite{Landau:1953um,Landau:1953gr,Migdal:1956tc}.
Elastic scatterings with particles in the thermal plasma or with other high-energy particles generate the transverse momentum that limits the coherence time.
The coefficient $\widehat q_{\mathrm{el}}$ measures the transverse momentum squared acquired per unit time by a charged particle.
We estimate it together with the Debye mass as~\cite{Mukaida:2015ria}
\begin{align}
 \widehat q_{\mathrm{el}}&\sim\alpha_g^2\sum_a\nu_a
 \int_{\boldsymbol p}f_a(1\pm f_a),
 \nonumber\\
 m_D^2&\sim\alpha_g\sum_a\nu_a
 \int_{\boldsymbol p}\frac{f_a}{p},
 \qquad\int_{\boldsymbol p}\equiv\int\frac{d^3p}{(2\pi)^3}.
 \label{eq:hard-general-scattering-moments}
\end{align}
The sum runs over species $a$ charged under the relevant gauge interaction, each with $\nu_a$ internal states and occupation $f_a$ per internal state at physical momentum magnitude $p=|\boldsymbol p|$.
Charge and group factors are suppressed in this parametric estimate.
The plus sign applies to bosons and the minus sign to fermions.
The Debye mass $m_D$ determines gauge screening, while $\widehat q_{\mathrm{el}}$ determines transverse diffusion during formation.

For daughter energy fractions of order unity, the relative transverse momentum $k_\perp$ acquired over the formation time $t_{\mathrm{form}}$ satisfies 
\begin{align}
 k_\perp^2\sim\widehat q_{\mathrm{el}}t_{\mathrm{form}}. 
 \label{eq:setup-lpm-formation}
\end{align}
The formation time follows by requiring the relative phase to become of order unity, 
\begin{align}
t_{\mathrm{form}}\sim\frac{E}{k_\perp^2}
 \sim\sqrt{\frac{E}{\widehat q_{\mathrm{el}}}}. 
\end{align}
Including the relevant coupling factors, the splitting rates
induced by Yukawa and gauge interactions are given by
\begin{align}
 \Gamma_y(E)&\sim c_y y^2
 \sqrt{\frac{\widehat q_{\mathrm{el}}}{E}}, \qquad \Gamma_g(E)\sim c_g\alpha_g
 \sqrt{\frac{\widehat q_{\mathrm{el}}}{E}}. 
 \label{eq:setup-lpm-rates}
\end{align}
The dimensionless coefficients $c_g$ and $c_y$ contain group factors and fixed logarithms.%
\footnote{
For splittings with comparable daughter energies, neglecting masses during LPM formation requires $m_{\phi,\mathrm{eff}}^2,m_{\psi,\mathrm{eff}}^2,m_{g,\mathrm{eff}}^2\ll\sqrt{E\widehat q_{\mathrm{el}}}$ for the modes carrying most of the energy.
The effective masses include vacuum and thermal contributions, so $E\gg m$ alone does not guarantee this condition.
}
The rate $\Gamma_y$ describes the medium-induced conversion of a neutral wall quantum into charged fermions through the Yukawa interaction.
The rate $\Gamma_g$ describes energy loss through gauge splittings with comparable daughter energies.
Explicit Standard-Model splitting kernels are given in Ref.~\cite{Mukaida:2022bbo}.

To estimate the splitting rates relative to the inverse duration of the phase transition, we first assume that an equilibrated bath dominates elastic scattering.
In this case, the diffusion coefficient is $\widehat q_b\simeq c_q\alpha_g^2T_{\mathrm{b}}^3$, where $c_q$ contains the degrees of freedom and the scattering logarithm.
Combining Eqs.~(\ref{eq:friedmann}), (\ref{eq:bath-density}), and (\ref{eq:setup-lpm-rates}), we obtain
\begin{align}
 \frac{\Gamma_g}{\beta}
 &\sim c_g\sqrt{c_q}\,\alpha_g^2
 \frac{T_{\mathrm{b}}}{\beta}\sqrt{\frac{T_{\mathrm{b}}}{E}}
 \nonumber\\
 &=c_g\sqrt{\frac{3c_q}{c_r}}\,
 \frac{\alpha_g^2\mpl}{\sqrt{ET_{\mathrm{b}}}}
 \frac{H}{\beta}\left(\frac{\rho_{\mathrm{b}}}{\rho_{\mathrm{tot}}}\right)^{1/2}
 \nonumber\\
 &\sim 3.67\times10^4\,c_g\sqrt{c_q}
 \left(\frac{\alpha_g}{0.1}\right)^2
 \left(\frac{g_*}{100}\right)^{-3/4}
 \left(\frac{\beta/H}{100}\right)^{-1/2}
 \left(\frac{\rho_0}{\rho_{\mathrm{tot}}}\right)^{-1/2}
 \left(\frac{\rho_{\mathrm b}}{\rho_{\mathrm{tot}}}\right)^{3/4}
 \nonumber\\
 &\quad\times
 \left(\frac{E}{\rho_0m/(6\sigma_0\beta)}\right)^{-1/2}
 \left(\frac{\sigma_0}{10m^3}\right)^{1/2}
 \left(\frac{m}{1\,\mathrm{TeV}}\right)
  \left(\frac{T_{\mathrm b}}{1\,\mathrm{TeV}}\right)^{-3/2},
 \label{eq:setup-gauge-hubble}\\
 \frac{\Gamma_y}{\beta}
 &\sim 10^{-7} 
 \frac{c_y }{c_g} 
 \lmk \frac{y}{10^{-4}} \rmk^{2}
 \lmk \frac{\alpha_g}{0.1} \rmk^{-1} 
 \frac{\Gamma_g}{\beta}.
 \label{eq:setup-yukawa-hubble}
\end{align}
Gauge showers can be much faster than the transition and cosmic expansion, as the above benchmark illustrates.
A sufficiently small $y$ can make scalar conversion slow compared with either time scale.
Note that these thermal estimates apply only when the bath dominates diffusion, while Eq.~(\ref{eq:setup-lpm-rates}) also applies to a nonthermal scattering medium for $\hat q_{\rm el}$.

The tension $\sigma_0$ is given by $\sigma_0=(\Delta\phi)^2m/6$ for a tanh wall profile.
The typical energy for the scalar quanta produced in the collision is $E \sim m \gamma / 2$, 
where the typical wall boost at collision is 
\begin{align}
 \gamma&\sim\frac{\rho_0}{3\sigma_0\beta}
 \simeq8.06\times10^{12}
\left(\frac{g_*}{100}\right)^{1/2}
\left(\frac{\beta/H}{100}\right)^{-1}
 \left(\frac{\rho_0}{\rho_{\mathrm{tot}}}\right)
 \left(\frac{\rho_{\mathrm b}}{\rho_{\mathrm{tot}}}\right)^{-1/2}
 \nonumber\\
 &\quad\times
 \left(\frac{\sigma_0}{10m^3}\right)^{-1}
 \left(\frac{T_{\mathrm b}}{1\,\mathrm{TeV}}\right)^2
 \left(\frac{m}{1\,\mathrm{TeV}}\right)^{-3}.
 \label{eq:setup-collision-boost}
\end{align}
For illustration, we take $c_g=c_y=c_q=1$, $y=10^{-4}$, $T_{\mathrm b}=0.05\,\mathrm{TeV}$, $m=1\,\mathrm{TeV}$, $g_*=100$, $\alpha_g=0.1$, $\beta/H=100$, $\sigma_0=10m^3$, and $\rho_0/\rho_{\mathrm b}=100$ with $\rho_{\mathrm{tot}}\simeq\rho_0$.
The characteristic wall boost is then $\gamma\simeq2.0\times10^{11}$, giving $E=\rho_0m/(6\sigma_0\beta)\simeq1.0\times10^{14}\,\mathrm{GeV}$.
These values give $\Gamma_g/\beta\simeq1.0\times10^5$ and $\Gamma_y/\beta\simeq1.0\times10^{-2}$. 
Gauge showers are therefore much faster than both expansion and the transition, while $y=10^{-4}$ already gives slow conversion compared with the transition.

Throughout this paper, we assume the hierarchy 
\begin{align}
 \frac{\Gamma_y}{\beta}
 &=\frac{H}{\beta}\frac{\Gamma_y}{H}\ll1,
 \qquad \Gamma_g\gg\max\left(H,\Gamma_y,\left|\dot T_{\mathrm b}/T_{\mathrm b}\right|\right),
 \label{eq:setup-slow-conversion-hierarchy}
\end{align}
at $t_{\rm end}$. 
The primary scalars first split into fermions, which then undergo gauge splittings, so the small Yukawa coupling limits the transfer of scalar energy to the bath.
This hierarchy allows us to treat the phase transition and subsequent thermalization separately. 
Section~\ref{sec:collision-spectrum} determines the spectrum of high-energy quanta after the phase transition. 
Section~\ref{sec:hard-scattering-estimates} then follows their thermalization through splittings. 
The second inequality in Eq.~(\ref{eq:setup-slow-conversion-hierarchy}) justifies treating gauge splittings as fast once Yukawa conversion produces charged fermions. 
The fast-cascade approximation for the gauge interaction is used after its initial relaxation via the Yukawa interaction, as considered in Sec.~\ref{sec:hard-scattering-estimates}.

As successive splittings degrade the particle energies to the
temperature scale of the background plasma, the particles
thermalize with the plasma.
We denote by $q_{\mathrm{heat}}$ the rate of energy transfer
from the nonthermal component to the thermal plasma per unit
physical volume.
Assuming that both components are relativistic and that
coherent fluid motion is negligible, their spatially averaged
energy densities evolve according to
\begin{align}
 \dot\rho_{\mathrm{nt}}+4H\rho_{\mathrm{nt}}
 &=q_{\mathrm{coll}}-q_{\mathrm{heat}},
 \label{eq:nonthermal-balance}\\
 \dot\rho_{\mathrm{b}}+4H\rho_{\mathrm{b}}
 &=q_{\mathrm{heat}},
 \label{eq:thermal-balance}
\end{align}
where a dot denotes $d/dt$.
Here, $q_{\mathrm{coll}}$ is the rate of energy transfer from
the uncollided bubble walls to the nonthermal scalar quanta per unit physical volume.
The spatially averaged energy density of the uncollided
bubble walls thus evolves according to
\begin{align}
 \dot\rho_{\mathrm{bubble}}+4H\rho_{\mathrm{bubble}}
 &=-\rho_0\dot P_1-q_{\mathrm{coll}}.
 \label{eq:wall-energy-balance}
\end{align}

When the nonthermal component initially dominates, we define the thermalization time $t_{\mathrm{th}}$ by requiring $\rho_{\mathrm{nt}}(t_{\mathrm{th}}) / \rho_{\mathrm{b}}(t_{\mathrm{th}}) = \mathcal{O}(1)$, so that the background plasma carries an order-one fraction of the relativistic energy.
Specifically, we set this ratio to unity at $t = t_{\mathrm{th}}$.
Note that the non-thermal component behaves as radiation for Hubble expansion. The time scale $t_{\mathrm{th}}$ therefore characterizes the redistribution of energy between the nonthermal and thermal relativistic components.

Expansion cools the bath, while deposition of collision energy heats it.
The rising temperature increases the splitting rate and accelerates further deposition.
Cosmic redshift also changes the energies entering the microscopic rates.
The resulting thermal history must therefore be obtained together with the evolving hard spectrum. 
In the subsequent sections, we follow thermalization to determine the temperature evolution and particle spectrum for the calculation of the GW spectrum and nonthermal DM production.

\section{Collision statistics and the particle injection spectrum}
\label{sec:collision-spectrum}

The post-transition kinetic calculation requires the initial scalar spectrum, which follows from the collision history and the energy released by each wall element.
In this section, we derive these quantities for the general nucleation rate $\widetilde\Gamma (\tau)$ and expansion history $a(\tau)$.
The wall radii and boosts follow Eqs.~(\ref{eq:bubble-radius}) and (\ref{eq:gamma-general}), while Eqs.~(\ref{eq:P1}) and (\ref{eq:I1}) specify their survival statistics.

\subsection{First-collision statistics and energy spectrum}
\label{sec:first-collision}
\label{sec:gamma-distributions}
\label{sec:collision-energy-source}

Consider a bubble nucleated at $(\tau_n,\boldsymbol x_n)$ and a wall element propagating in the direction $\widehat{\boldsymbol n}$. Its trajectory is given by $\boldsymbol x(\tau)=\boldsymbol x_n+\widehat{\boldsymbol n}(\tau-\tau_n)$. 
We are interested in the probability that this wall element undergoes its first collision with another bubble at time $\tau$.

The probability that a given point has been reached by a bubble by $\tau$ is $1-P_1(\tau)$, with $P_1$ given by Eq.~(\ref{eq:P1}). For a bubble that actually nucleated at $\tau_n$, the probability that the wall element survives without collision until $\tau$ is given by the conditional survival factor~\cite{Megevand:2020klf}
\begin{align}
\exp[-I_1(\tau)+I_1(\tau_n)]
=\frac{P_1(\tau)}{P_1(\tau_n)},
\end{align}
where $P_1(\tau)=e^{-I_1(\tau)}$.
The probability of its first collision occurring between $\tau$ and $\tau+d\tau$ follows by differentiating the survival probability, 
\begin{align}
\frac{P_1(\tau)}{P_1(\tau_n)}I_1'(\tau)d\tau.
\end{align}
Multiplying this by the actual nucleation density of the original bubble, $\widetilde\Gamma(\tau_n)P_1(\tau_n)d\tau_n$, gives the combined weight
\begin{align}
\widetilde\Gamma(\tau_n)P_1(\tau)I_1'(\tau)d\tau_n\,d\tau.
\end{align}
This gives the expected number of bubbles nucleated per unit comoving volume between $\tau_n$ and $\tau_n+d\tau_n$ for which the specified wall element first collides between $\tau$ and $\tau+d\tau$.

The energy per unit area of an uncollided spherical wall is independent of direction.
Integrating over its surface gives the wall energy
\begin{align}
 E_B(\tau,\tau_n)=4\pi R_B^2(\tau;\tau_n)\sigma_0\gamma_B(\tau,\tau_n).
 \label{eq:collision-weights}
\end{align}
This energy is converted to scalar quanta after the collision. 
The conversion factor is represented by the energy-fraction kernel defined in Eq.~(\ref{eq:kernel-normalization}), 
where $E_BK/E$ gives the number of scalar quanta per logarithmic energy interval from a wall of energy $E_B$.%
\footnote{
The leading free-passage result separates into contributions from the two incident walls, as derived in Sec.~\ref{app:kernel-oblique}.
}
Integrating over $\tau_n$ with the wall energy and the kernel gives 
\begin{align}
 \frac{d \tilde{n}_{\phi}}{d \tau} (E) = {}&\frac{1}{E}
 P_1(\tau)I_1'(\tau)
\int_{\tau_i}^{\tau}d\tau_n\,\widetilde\Gamma(\tau_n)
 4\pi R_B^2(\tau;\tau_n) \sigma_0 \gamma_B(\tau,\tau_n)
 K\!\left(E ; \gamma_B(\tau,\tau_n) \right).
 \label{eq:scalar-injection-rate}
\end{align}
The quantity $d\widetilde n_\phi/d\tau$ denotes the injection rate into a logarithmic interval of physical energy per unit comoving volume and conformal time. 
The energy $E$ in this rate is evaluated at the injection time $\tau$.

The particles redshift after production. 
We evaluate the spectrum at $\tau_{\mathrm{end}}$, fixed by Eq.~(\ref{eq:transition-end}).
We assume that injection has ended by this time and that the energy-carrying modes have not yet thermalized.
At completion, $n_{\phi,\mathrm{end}}(E)$ is the physical number density per logarithmic interval of the energy $E$.
A particle observed at $E$ was injected with energy $E_{\mathrm{inj}}= a_{\rm end} E/a(\tau)$.
Integrating over $\tau$ and converting to physical number density, we obtain 
\begin{align}
 n_{\phi,\mathrm{end}}(E)={}&\frac{4\pi\sigma_0}{a_{\mathrm{end}}^3}
 \int_{\tau_i}^{\tau_{\mathrm{end}}}d\tau\,\frac{P_1(\tau)I_1'(\tau)}{E_{\mathrm{inj}}}
\int_{\tau_i}^{\tau}d\tau_n\,\widetilde\Gamma(\tau_n)
 R_B^2(\tau;\tau_n)\gamma_B(\tau,\tau_n)
  K\!\left(E_{\mathrm{inj}}(\tau) ; \gamma_B(\tau,\tau_n) \right).
 \label{eq:post-collision-number-spectrum}
\end{align}
The factor $1/E_{\mathrm{inj}}$ converts energy at injection to particle number.
The factor $a_{\mathrm{end}}^{-3}$ converts comoving number density to physical number density at completion.
Equation~(\ref{eq:post-collision-number-spectrum}) includes expansion throughout injection and applies to arbitrary $\widetilde\Gamma$ and $a$.

The scalar energy density at the end of the phase transition is
given by 
\begin{align}
 \rho_{\phi,\mathrm{end}}=\int d\ln E\,E n_{\phi,\mathrm{end}}(E). 
\end{align}
The physical collision energy source follows by integrating the injection rate over energy,
\begin{align}
 q_{\mathrm{coll}}(t)
 &=\frac{1}{a^4(\tau)}\int d\ln E\,E\frac{d\widetilde n_\phi}{d\tau}(E)
 =\frac{P_1(\tau)I_1'(\tau)}{a^4(\tau)}
 \int_{\tau_i}^{\tau}d\tau_n\,\widetilde\Gamma(\tau_n)E_B(\tau,\tau_n).
 \label{eq:collision-energy-source}
\end{align}
The factor $a^{-4}$ converts comoving volume and conformal time to physical volume and time.

\subsection{Analytic spectrum for negligible expansion}
\label{sec:rapid-spectrum}

For the analytic limit and numerical benchmarks, we take the physical nucleation rate to be
\begin{align}
 \Gamma(t)&=\Gamma_*\exp[\beta_\Gamma(t-t_*)]. 
 \label{eq:benchmark-exponential-rate}
\end{align}
For negligible expansion and $t_i \to -\infty$, we obtain 
\begin{align}
 I_1(t) = \frac{8\pi}{\beta_\Gamma^4} \Gamma(t). 
\end{align}
We normalize the scale factor such that $a_*=a(t_*)=1$,
where $t_*\equiv t(\tau_*)$. 
Here $\Gamma_*\equiv\Gamma(t_*)$ and $\beta_\Gamma=d\ln\Gamma/dt$ is constant.
The condition $I_1(\tau_*)=1$ fixes $\Gamma_*$ using the survival exponent in Eq.~(\ref{eq:I1}).
The rate exponent $\beta_\Gamma$ coincides with $\beta$ in Eq.~(\ref{eq:beta}) for negligible expansion.
The characteristic wall boost and particle energy are
\begin{align}
 \gamma_*&\equiv\frac{\rho_0}{3\sigma_0\beta_\Gamma},
 \qquad E_*\equiv\frac{\gamma_*}{\ell_0}.
 \label{eq:benchmark-energy-scale}
\end{align}
Here $\gamma_*$ is the flat-space wall boost at a time $\beta_\Gamma^{-1}$ after nucleation, and $E_*=E_\gamma(\gamma_*)$ is its typical energy scale from Eq.~(\ref{eq:hard-scale}).

We define the completion time of the phase transition $t_{\mathrm{end}}$ by
\begin{align}     
I_1(t_{\mathrm{end}})&=I_{1,\mathrm{end}}\equiv\ln(10^3), 
 \label{eq:benchmark-times}
\end{align}
at which the false-vacuum fraction is $P_1(t_{\mathrm{end}})=10^{-3}$.
For negligible expansion, this condition gives $\tau_{\mathrm{end}}-\tau_* = \widetilde\beta^{-1}\ln[\ln(10^3)]\simeq2\widetilde\beta^{-1}$.
Then the energy density of scalar quanta is given by 
\begin{align}
 \rho_{\phi,\mathrm{end}}^{(\mathrm{flat})} 
 &= \int_{\tau_i}^{\tau_{\rm end}}d\tau\,\rho_0 P_1 I_1 I_1'
 \nonumber\\
 &= \rho_0 (1 - (1+I_{1, \rm end}) e^{-I_{1, \rm end}}) \simeq \rho_0. 
 \label{eq:rhoendflat}
\end{align}

For negligible expansion, the boost scale in Eq.~(\ref{eq:benchmark-energy-scale}) gives $\gamma/\gamma_*=\beta(t-t_n)=\beta_\Gamma(t-t_n)$.
In the ultrarelativistic limit, the contribution from
the small-$\gamma$ region is negligible, allowing us
to extend the lower integration bound to $\gamma=0$.
Integrating Eq.~(\ref{eq:post-collision-number-spectrum}) in this limit and using Eq.~(\ref{eq:rhoendflat}) gives
\begin{align}
 n_{\phi,\mathrm{end}}^{(\mathrm{flat})}(E)
 &=\frac{\rho_{\phi,\mathrm{end}}^{(\mathrm{flat})}}{6E}
 \int_0^\infty\frac{d\gamma}{\gamma_*}
 \left(\frac{\gamma}{\gamma_*}\right)^3 e^{-\gamma/\gamma_*}
 K^{(\mathrm{LO})}(E;\gamma)
 \nonumber\\
 &\simeq\frac{\rho_{\phi,\mathrm{end}}^{(\mathrm{flat})}}{E_*}
 \begin{cases}
 1/\pi,& m\ll E\ll E_*,\\[4pt]
 \dfrac{\pi^{7/4}}{2}\left(\dfrac{E}{E_*}\right)^{9/4}
 e^{-2\sqrt{\pi E/E_*}},& E\gg E_* .
 \end{cases}
 \label{eq:rapid-completion-shape}
\end{align}
The nucleation rate and the wall area give a boost weight proportional to $\gamma^2e^{-\gamma/\gamma_*}$ at fixed collision time, and the wall Lorentz factor contributes one more power of $\gamma$ (see also Ref.~\cite{Lewicki:2022pdb}). 
The number spectrum per logarithmic interval is flat below $E_*$ and has a stretched-exponential tail. 
The low-energy plateau follows because $K/E$ is independent of $E$ below the wall scale, and averaging over wall boosts preserves this behavior.
The high-energy exponential follows from a saddle-point estimate of $\exp[-\gamma/\gamma_*-2\pi E/(m\gamma)]$.
The two terms suppress large wall boosts and high-momentum Fourier modes, respectively.
The stationary point is $\gamma=\sqrt{2\pi E\gamma_*/m}$, giving $\exp[-2\sqrt{\pi E/E_*}]$.

\subsection{Numerical spectra with expansion}
\label{sec:completion-spectra}

We evaluate Eq.~(\ref{eq:post-collision-number-spectrum}) with the tanh-wall kernel of Eq.~(\ref{eq:kernel-leading-result}) for radiation domination and initially vacuum-dominated expansion.
Both backgrounds use the exponential nucleation law of Eq.~(\ref{eq:benchmark-exponential-rate}).
For the initially vacuum-dominated background, we use fourth-order Runge--Kutta evolution with $\Delta(\beta_\Gamma t)=0.004$ from $8\pi\Gamma(t_i)/\beta_\Gamma^4=e^{-40}$.
For radiation domination, the nucleation integrals instead extend from the initial Big Bang singularity $t_{\mathrm{BB}}$, with $t-t_{\mathrm{BB}}=\tau^2/(2\tau_*)$.
The condition $I_1(t_*)=1$ fixes $\Gamma_*$ using this lower limit.

\begin{figure*}[t]
 \centering
 \includegraphics[width=0.8\textwidth]{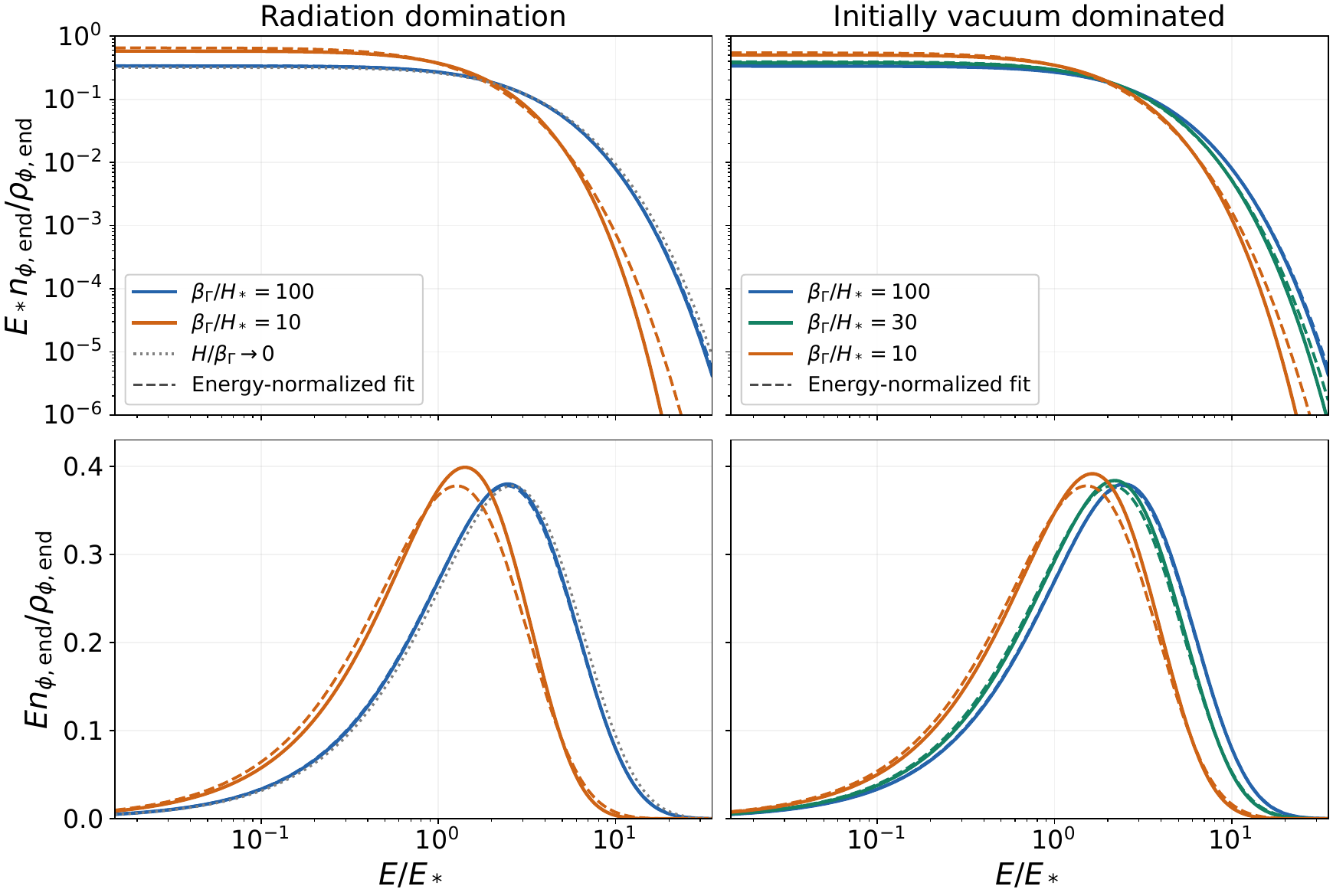}
 \caption{Particle spectra at $P_1(t_{\mathrm{end}})=10^{-3}$ for exponential nucleation and the leading tanh-wall kernel.
The left and right columns use radiation domination by a decoupled component and initially vacuum-dominated coupled expansion, respectively.
The upper panels show $E_*n_{\phi,\mathrm{end}}(E)/\rho_{\phi,\mathrm{end}}$ and the lower panels show $E n_{\phi,\mathrm{end}}(E)/\rho_{\phi,\mathrm{end}}$, versus $E/E_*$.
Solid curves are collision integrals for the indicated $\beta_\Gamma/H_*$, dashed curves are the energy-normalized flat-shape fits in Table~\ref{tab:completion-spectrum-fits}, and the gray dotted curve is the rapid-transition limit.}
 \label{fig:completion-spectra}
\end{figure*}

The left panels of Fig.~\ref{fig:completion-spectra} show radiation domination throughout the phase transition, and the gray dotted curve gives the negligible-expansion limit of Sec.~\ref{sec:rapid-spectrum}. 
In this case, we use
$a(\tau)= \tau/\tau_*$, $H_*=1/\tau_*$.
For $\beta_\Gamma/H_*=100$ and $10$, the inverse durations are $\beta/H_*\simeq100.135$ and $13.056$.

The right panels show the results for the initially
vacuum-dominated case, with the Hubble rate associated
with the vacuum energy defined as
$H_{\mathrm{vac}}\equiv\sqrt{\rho_0/(3\mpl^2)}$. 
For initially vacuum-dominated expansion, the runs with $\beta_\Gamma/H_*=100$, $30$, and $10$ have $\beta_\Gamma/H_{\mathrm{vac}}=98.452$, $28.553$, and $8.798$, respectively, and $H_{\mathrm{end}}/H_{\mathrm{vac}}\simeq0.952$, $0.856$, and $0.669$.

Fig.~\ref{fig:completion-spectra} shows an approximately constant scalar number per logarithmic energy below a smooth cutoff.
We fit the numerical spectra with the flat-space shape of Eq.~(\ref{eq:rapid-completion-shape}), rescaling its boost scale $\gamma_*$ to $\gamma_{\mathrm{fit}}$.
The corresponding spectrum is
\begin{align}
 n_{\phi,\mathrm{end}}^{(\mathrm{fit})}(E)
 &=\frac{\rho_{\phi,\mathrm{end}}}{6E}
 \int_0^\infty du\,u^3e^{-u}
 K^{(\mathrm{LO})}(E;u\gamma_{\mathrm{fit}}),
 \label{eq:completion-cutoff-fit}
\end{align}
where $u=\gamma/\gamma_{\mathrm{fit}}$ and $E_{\mathrm{fit}}=\gamma_{\mathrm{fit}}/\ell_0$.
The normalization of $K$ fixes the energy integral to $\rho_{\phi,\mathrm{end}}=\int d\ln E\,E n_{\phi,\mathrm{end}}(E)$ from the numerical spectrum.
Thus $\gamma_{\rm fit}$ is the sole fit parameter.

The fit minimizes the largest sampled relative error over $0.03E_*\leq E\leq E_{99}$.
The energy below $E_{99}$ is $99\%$ of $\rho_{\phi,\mathrm{end}}$.
Table~\ref{tab:completion-spectrum-fits} gives the fitted scales and errors.
For smaller $\beta_\Gamma/H_*$, redshift becomes more important and reduces both $\rho_{\phi,\mathrm{end}}/\rho_0$ and $E_{\mathrm{fit}}/E_*$. 
A mass threshold or matching to the thermal bath must regulate the logarithmically divergent number integral $\int d\ln E\,n_{\phi,\mathrm{end}}$ of the massless fit.

\begin{table*}[t]
 \centering
 \small
 \setlength{\tabcolsep}{4pt}
 \begin{tabular}{lccccc}
 \toprule
 Background & $\beta_\Gamma/H_*$ & $\rho_{\phi,\mathrm{end}}/\rho_0$ & $E_{\rm fit}/E_*$ & Fit range in $E/E_*$ & Max. error \\
 \midrule
 Initially vacuum dominated & $100$ & $0.90$ & $0.94$ & $0.03$--$12.5$ & $1.2\%$ \\
 Initially vacuum dominated & $30$ & $0.73$ & $0.81$ & $0.03$--$10.6$ & $3.7\%$ \\
 Initially vacuum dominated & $10$ & $0.44$ & $0.58$ & $0.03$--$7.4$ & $8.2\%$ \\
 Radiation dominated & $100$ & $0.90$ & $0.93$ & $0.03$--$12.5$ & $1.3\%$ \\
 Radiation dominated & $10$ & $0.51$ & $0.49$ & $0.03$--$6.0$ & $12\%$ \\
 \bottomrule
 \end{tabular}
 \caption{
Energy-normalized fits from Eq.~(\ref{eq:completion-cutoff-fit}) to the spectra in Fig.~\ref{fig:completion-spectra}.
The error is the maximum sampled $|n_{\phi,\mathrm{end}}^{(\mathrm{fit})}/n_{\phi,\mathrm{end}}-1|$ over the stated interval.
}
 \label{tab:completion-spectrum-fits}
\end{table*}

We use the fitted spectrum in Eq.~(\ref{eq:completion-cutoff-fit}) as the initial condition for the kinetic calculation in Sec.~\ref{sec:hard-scattering-estimates}.

\section{Thermal cascades for high-energy particles}
\label{sec:hard-scattering-estimates}

We now evolve the initial scalar spectrum of Sec.~\ref{sec:collision-spectrum} and derive the charged-particle cascade and its energy transfer to the thermal bath.
We use the slow-conversion hierarchy in Eq.~(\ref{eq:setup-slow-conversion-hierarchy}), so the charged daughters relax much faster than the original high-energy scalars.
Specifically, we assume that the gauge group is non-Abelian, and the relevant particles are relativistic.
We leave the transverse diffusion coefficient $\widehat q_{\mathrm{el}}$ unspecified until Sec.~\ref{sec:hard-conformal-clock}, where we assume that it is determined by scattering in the equilibrated bath.

\begin{figure*}[t]
 \centering
 \includegraphics[width=0.98\textwidth]{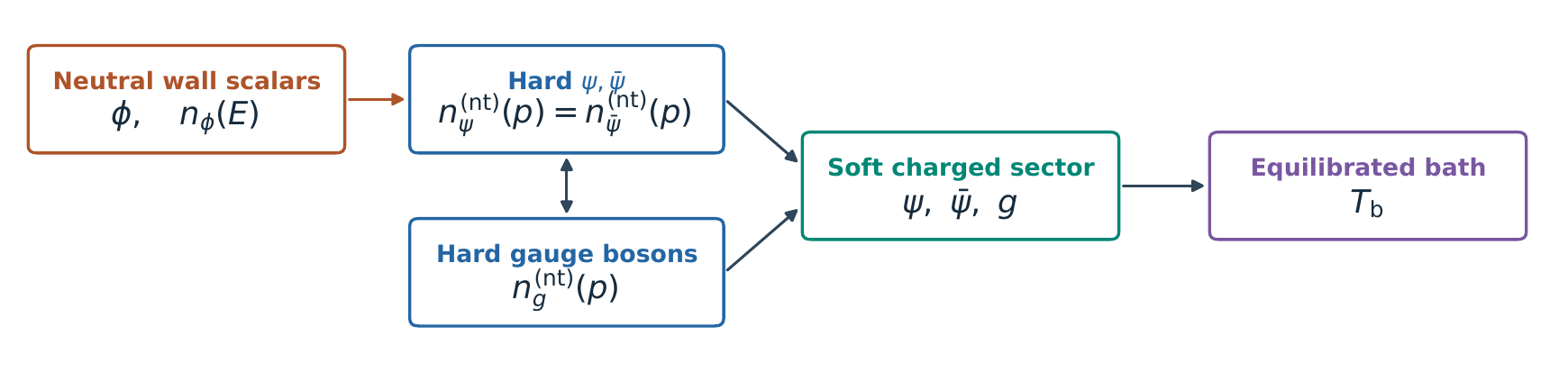}
 \caption{Particle populations and energy flow during thermalization.
The first splitting, Yukawa conversion of wall scalars into hard fermions, is the bottleneck.
In the regime considered here, the subsequent gauge cascade and equilibration proceed faster than scalar conversion and cosmic expansion.
Although hard charged particles split rapidly, their finite splitting time sustains a nonzero hard-particle spectrum as long as scalar conversion continues. 
The soft charged sector equilibrates rapidly, so we treat it as part of the bath.
}
 \label{fig:thermalization-sequence}
\end{figure*}

Fig.~\ref{fig:thermalization-sequence} summarizes the particle populations.
The scalar is gauge neutral and does not experience gauge splitting. 
We denote by $n_a^{(\mathrm{nt})}(p)$ the nonthermal
contribution to the number density spectrum of hard fermions
($a=\psi$), antifermions ($a=\bar\psi$), and gauge bosons
($a=g$).
The fast charged cascade follows the slowly varying source and medium quasi-statically, while relatively slow Yukawa conversion controls the initial splitting time scale.

\subsection{Scalar energy density}
\label{sec:scalarrho}

We consider the splitting of scalar quanta via the couplings in Eq.~(\ref{eq:yukawa-interaction}).
We take $n_\phi(E,t_{\mathrm{end}})=n_{\phi,\mathrm{end}}^{(\mathrm{fit})}(E)$ from Eq.~(\ref{eq:completion-cutoff-fit}),%
\footnote{
Our $n_a(p,t)$ is related to the occupations $f_a(p,t)$ 
via $n_a(p,t) =\nu_a p^3 f_a(p,t) /(2\pi^2)$ with multiplicities $\nu_a$ for particle species $a$ ($= \phi, \psi, \bar{\psi}, g$). 
Thus $n_a$ denotes number density per logarithmic momentum interval, with energy replacing momentum for the relativistic scalars.
}
with total energy density $\rho_{\phi,\mathrm{end}}$ and fitted boost scale $\gamma_{\mathrm{fit}}$.
In a medium characterized by the elastic scattering diffusion coefficient $\widehat q_{\mathrm{el}}$, the leading LPM estimates are given by Eq.~(\ref{eq:setup-lpm-rates}). 
We focus on the energy range in which medium-induced
conversion dominates, and inverse reactions involving
hard daughter particles can be neglected.

After injection ends, redshift and Yukawa conversion give
\begin{align}
 \partial_t n_\phi (E,t) +3Hn_\phi (E,t) -HE\partial_E n_\phi (E,t)
 &=-\Gamma_y n_\phi,
 \label{eq:kinetic-streaming}
\end{align}
where $3Hn_\phi (E,t)$ comes from the dilution of number density by expansion and $-HE\partial_E n_\phi (E,t)$ comes from the redshift of the particle energy $E$. 
Multiplying by $E$ and integrating over $d\ln E$ gives 
\begin{align}
 \dot\rho_\phi+4H\rho_\phi = -q_y(t).
 \label{eq:scalar-energy-balance} 
\end{align}
The energy transferred into the charged cascade per unit volume and time is
\begin{align}
 q_y(t)&\equiv\int d\ln E\,E\Gamma_y(E,t)n_\phi(E,t),
 \label{eq:yukawa-energy-source}\\
 &\simeq c_y y^2\sqrt{\widehat q_{\mathrm{el}}}\int d\ln E\,E^{1/2}n_\phi(E,t).
 \label{eq:yukawa-cutoff-energy-source}
\end{align}
At $t = t_{\rm end}$, 
the spectral integral in Eq.~(\ref{eq:yukawa-cutoff-energy-source}) can be calculated as 
\begin{align}
 \int d\ln E\,E^{1/2}n_{\phi,\mathrm{end}}^{(\mathrm{fit})}(E)
 &=\frac{\rho_{\phi,\mathrm{end}}}{\sqrt{E_{\mathrm{fit}}}}
 \lkk \frac16 \int_0^\infty d u u^{5/2} e^{-u} \rkk
 \lkk \int_0^\infty dx x^{-3/2} K(x) \rkk, 
\nonumber\\
 &=\frac{\rho_{\phi,\mathrm{end}}}{\sqrt{E_{\mathrm{fit}}}}\,
 \frac{45\zeta(3/2)}{64\sqrt{\pi}}
 \simeq 1.036\,\frac{\rho_{\phi,\mathrm{end}}}{\sqrt{E_{\mathrm{fit}}}}. 
 \label{eq:initial-lpm-moment}
\end{align}
Here $u=\gamma/\gamma_{\mathrm{fit}}$, $x=E/(uE_{\mathrm{fit}})$, $K(x)$ is the dimensionless shape in Eq.~(\ref{eq:kernel-leading-result}), and $\zeta$ is the Riemann zeta function.
The first factor in the first line gives $5\sqrt{\pi}/16$ 
and the second gives $9\zeta(3/2)/(4\pi)$.
The energy injection rate at $t = t_{\rm end}$ is therefore given by 
\begin{align}
 q_y(t_{\mathrm{end}}) \simeq 1.036\,\rho_{\phi,\mathrm{end}}\Gamma_y(E_{\mathrm{fit}},t_{\mathrm{end}}).
 \label{eq:qy}
\end{align}
The energy injection per logarithmic scalar energy is proportional to $E^{1/2}$ below the cutoff, so the dominant energy comes from its upper range.

\subsection{Stationary energy flow and charged particle spectrum}
\label{sec:lpm-operator}

High-energy particles produced by the source undergo successive splittings and transfer their energy to lower momenta. 
Because gauge interactions are fast (see Eq.~(\ref{eq:setup-gauge-hubble})), the cascade relaxes on a time scale short compared with expansion, heating, and changes in the scalar source.
At leading order, we neglect the slow time evolution, cosmological dilution, and momentum redshift relative to the splitting terms.
The charged distributions then satisfy the quasi-stationary balance
\begin{align}
 0&\simeq S_a(p,t)+C_a^{(\mathrm{gain})}[n](p,t)
 -C_a^{(\mathrm{loss})}[n](p,t).
 \label{eq:cascade-stationary-equation}
\end{align}
The collision terms $C_a^{(\mathrm{gain})}$ and $C_a^{(\mathrm{loss})}$ give the contributions from splittings that populate and depopulate the momentum bin of species $a$, respectively.
They contain $\psi\to\psi g$, $g\to gg$, and $g\to\psi\bar\psi$, including their daughter contributions (see, e.g., Ref.~\cite{Mukaida:2022bbo}).
For example, the loss term for $\psi$ is $C_\psi^{(\mathrm{loss})}=\Gamma_{\psi\to\psi g}n_\psi$.

The source $S_a$ comes from the splitting of scalar quanta via the Yukawa interaction $\phi(P) \to \psi(xP) + \bar{\psi}((1-x)P)$ and is given by 
\begin{align}
 S_\psi(p,t)&= \left. p \int_p^\infty \frac{dP}{P^2} n_\phi(P,t) \frac{d \Gamma_y}{dx} (P,x;t) \right|_{x=p/P}
 \nonumber\\
 &= \int_0^1 dx
 n_\phi(p/x,t)
 \left.\frac{d\Gamma_y}{dx}(P,x;t) \right|_{P=p/x}, 
 \label{eq:cascade-yukawa-source}
\end{align}
with $S_{\bar{\psi}} = S_\psi$ and $S_g = 0$, 
where $P$ is the parent scalar energy and $x$ is the fermion energy fraction. 
In the neutral-parent diffusion approximation, the LPM rate has the energy-fraction dependence motivated by the kernels of Ref.~\cite{Mukaida:2022bbo},%
\footnote{
The Yukawa kernel in Ref.~\cite{Mukaida:2022bbo} contains a factor $1/[x(1-x)]$.
For a neutral parent and oppositely charged daughters in the diffusion approximation, $\mu_\perp^2\propto\sqrt{x(1-x)}$, giving the displayed $[x(1-x)]^{-1/2}$ dependence. 
}
\begin{align}
 \frac{d\Gamma_y}{dx}(P,x;t)&\simeq
 \frac{\Gamma_y(P,t)}{\pi\sqrt{x(1-x)}},
 \label{eq:yukawa-differential-source}
\end{align}
where $\Gamma_y(P,t)$ is given by Eq.~(\ref{eq:setup-lpm-rates}). 
When $n_\phi(P,t)$ is approximately independent of $P$, these sources scale as
\begin{align}
 S_\psi(p,t)\propto p^{-1/2},
 \label{eq:cascade-source-power}
\end{align}
away from the lower physical threshold and the upper cutoff.
Before substantial scalar depletion, the characteristic injection energy redshifts as $E_{\mathrm{fit}}a_{\mathrm{end}}/a(t)$.
The energy injected into fermions, as quantified by $p S_\psi(p,t)$, is therefore dominated by momenta near the upper cutoff, $p\sim E_{\mathrm{fit}} a_{\mathrm{end}}/a(t)$.

As energy injection is dominated by momenta near $p \sim E_{\rm fit}a_{\mathrm{end}}/a(t)$, 
we can consider a stationary energy flow below that energy scale, neglecting $S_\psi(p,t)$ for $p \ll E_{\rm fit}a_{\mathrm{end}}/a(t)$. 
The shape of the stationary spectrum of $n_\psi(p,t)$ for $p \ll E_{\rm fit}a_{\mathrm{end}}/a(t)$ is therefore determined by the balance between the energy gain and loss via the gauge splittings. 
Then, since the splitting rate is proportional to $p^{-1/2}$, the energy density per logarithmic momentum interval $p n_a (p,t)$ should scale as $p^{1/2}$~\cite{Harigaya:2014waa,Mukaida:2022bbo}, or
\begin{align}
 n_a^{(\mathrm{nt})}(p,t)&\simeq r_a d(t)p^{-1/2},
 \qquad \sum_a r_a=1,
 \label{eq:cascade-stationary-spectrum}\\
 q_y(t)&\simeq c_{\mathrm{flux}}\alpha_g\sqrt{\widehat q_{\mathrm{el}}(t)}\,d(t).
 \label{eq:cascade-flux-normalization}
\end{align}
Here $r_a$ describes the relative contributions of different particle species. 
The coefficients $r_a$ and $c_{\mathrm{flux}}$ can be determined by solving the coupled kinetic equations while retaining the full energy-fraction dependence of the splitting kernels.

In this regime, the energy density of hard particles is dominated by momenta near the characteristic injection scale, $p\sim E_{\mathrm{fit}}a_{\mathrm{end}}/a(t)$. 
Since subsequent splittings occur increasingly rapidly, the timescale for energy transfer to the soft sector is set by $\Gamma_g^{-1}(E_{\mathrm{fit}}a_{\mathrm{end}}/a(t),t)$.
The hard-particle energy density per logarithmic momentum interval near the injection scale is therefore of order the energy injected over this timescale,
\begin{align}
 \left.\sum_a p n_a^{(\mathrm{nt})}(p,t)\right|_{p\sim E_{\mathrm{fit}}a_{\rm end}/ a(t)}
 &\sim\Gamma_g^{-1}(E_{\mathrm{fit}}a_{\rm end}/ a(t),t)q_y(t).
\end{align}
Combining Eqs.~(\ref{eq:yukawa-cutoff-energy-source}) and (\ref{eq:cascade-flux-normalization}), we find
\begin{align}
 d(t)&\simeq\frac{c_y y^2}{c_{\mathrm{flux}}\alpha_g}
 \int d\ln E\,E^{1/2}n_\phi(E,t). 
 \label{eq:cascade-amplitude}
\end{align}
Before substantial scalar depletion, this gives
\begin{align}
 n_a^{(\mathrm{nt})}(p,t) &\sim r_a \frac{c_y y^2}{c_{\mathrm{flux}} \alpha_g} \frac{ \rho_{\phi,\rm end}}{\sqrt{E_{\rm fit} p}} \lmk \frac{a_{\rm end}}{a} \rmk^{7/2},
 \label{eq:cascade-amplitude2}
\end{align}
for $a= \psi, \bar{\psi}, g$. 
The explicit dependence on $\widehat q_{\mathrm{el}}$ cancels because both the energy injection rate and the cascade flux are proportional to $\sqrt{\widehat q_{\mathrm{el}}}$.

\subsection{Temperature evolution for background plasma}
\label{sec:hard-conformal-clock}

The dilute solution in Eq.~(\ref{eq:cascade-amplitude2}) cannot be extrapolated to arbitrarily low momenta.
Assuming that interactions within the soft sector establish
thermal equilibrium with vanishing chemical potentials,
the occupation numbers are given by
\begin{align}
 f_\psi^{(\mathrm{eq})}(p)=\frac{1}{e^{p/T_{\mathrm{b}}}+1} 
 \qquad f_g^{(\mathrm{eq})}(p)&=\frac{1}{e^{p/T_{\mathrm{b}}}-1}. 
 \label{eq:cascade-thermal-core}
\end{align}
In the low-momentum limit,
the fermion occupation number approaches $1/2$, whereas gauge boson occupation number
approaches $T_{\mathrm{b}}/p$.
We match the hard cascade to the thermal bath at $p_{\mathrm m}=c_{\mathrm m}T_{\mathrm{b}}$, with $c_{\mathrm m}$ of order a few, assuming that interactions
efficiently maintain thermal equilibrium below this scale.
Energy continuously deposited into the thermal bath through
the gauge cascade contributes to heating the background plasma.

The background plasma obeys 
\begin{align}
 \dot\rho_{\mathrm{b}}+4H\rho_{\mathrm{b}} = q_{\mathrm{heat}},
 \label{eq:conversion-limited-energy-balance}
\end{align}
where $q_{\mathrm{heat}}$ represents the energy injection as particles are thermalized. 
Because the charged cascade relaxes much faster than scalar conversion, we approximate 
\begin{align}
 q_{\mathrm{heat}}&\simeq q_y,
\end{align}
and neglect the small energy stored in the charged cascade.
The slow scalar conversion therefore controls heating when the charged cascade and the thermal core relax rapidly.

We consider the case in which an equilibrated thermal plasma dominates both diffusion and screening.%
\footnote{
If the initial bath is sufficiently dilute, nonthermal charged particles can instead dominate $\widehat q_{\mathrm{el}}$ in Eq.~(\ref{eq:hard-general-scattering-moments}).
The bath-dominated approximation used here applies once the equilibrated component dominates this coefficient.
}
In this case, the diffusion coefficient and Yukawa splitting rate are
\begin{align}
 \widehat q_b&\simeq c_q\alpha_g^2T_{\mathrm{b}}^3, \qquad \Gamma_y(E,T_{\mathrm{b}})\simeq
 c_y\sqrt{c_q}\,y^2\alpha_g
 \frac{T_{\mathrm{b}}^{3/2}}{\sqrt E}.
 \label{eq:yukawa-bath-rate}
\end{align}

The initial bath temperature is $T_{\mathrm{end}}\equiv T_{\mathrm{b}}(t_{\mathrm{end}})$.
It includes the energy thermalized during the transition and must be matched to the collision history.
For a rapid transition with $H_*/\beta\ll1$, we estimate the energy deposited into the bath by $t_{\mathrm{end}}$ using the final injection rate over a physical interval of order $\beta^{-1}$. 
When the redshifted initial bath is negligible, Eqs.~(\ref{eq:qy}) and (\ref{eq:yukawa-bath-rate}) give the self-consistent estimate
\begin{align}
 c_rT_{\mathrm{end}}^4
 &\sim \frac{1}{\beta} q_y(t_{\mathrm{end}}) 
 \nonumber\\
 &\sim\frac{c_y\sqrt{c_q}\,y^2\alpha_g\rho_{\phi,\mathrm{end}}}{\beta\sqrt{E_{\mathrm{fit}}}}
 T_{\mathrm{end}}^{3/2}.
 \label{eq:transition-bath-self-consistency}
\end{align}
Solving this relation and retaining the initial bath contribution gives
\begin{align}
 T_{\mathrm{end}}
 &\sim\max\left[
 \frac{a(t_i)}{a_{\mathrm{end}}}T_{\mathrm b}(t_i),\,
 \left(\frac{c_y\sqrt{c_q}\,y^2\alpha_g\rho_{\phi,\mathrm{end}}}{c_r\beta\sqrt{E_{\mathrm{fit}}}}\right)^{2/5}
 \right].
 \label{eq:transition-temperature-matching}
\end{align}
The estimate assumes rapid charged relaxation and a nonzero seed bath, with scalar depletion negligible during the transition.
We neglect depletion of the initial scalar spectrum as a small correction and evaluate the initial total energy to the same accuracy.

For notational convenience, we define
the reference temperature $T_{\mathrm{inst}}$ as the bath temperature for instantaneous thermalization at $t_{\mathrm{end}}$. 
We also define $\Gamma_{y,\mathrm{inst}}$ as the rate at that temperature and energy $E_{\mathrm{fit}}$.
They are given by 
\begin{align}
 T_{\mathrm{inst}}^4&\equiv T_{\mathrm{end}}^4+\rho_{\phi,\mathrm{end}}/c_r, \qquad \Gamma_{y,\mathrm{inst}}\equiv c_y\sqrt{c_q}\,y^2\alpha_g
 \frac{T_{\mathrm{inst}}^{3/2}}{\sqrt{E_{\mathrm{fit}}}}.
 \label{eq:relaxation-normalizations}
\end{align}
The reference temperature $T_{\mathrm{inst}}$ is fixed by the initial interacting energy and need not equal the physical temperature at thermalization when expansion is appreciable.

We normalize the conformal quantities at $a=a_{\mathrm{end}}$ and use the variables 
\begin{align}
 \eta&\equiv a_{\mathrm{end}}(\tau-\tau_{\mathrm{end}}),
 \qquad A_{\mathrm{exp}}\equiv a/a_{\mathrm{end}},
 \nonumber\\
 \overline E&\equiv A_{\mathrm{exp}}E,
 \quad\overline T_{\mathrm{b}}\equiv A_{\mathrm{exp}}T_{\mathrm{b}},
 \nonumber\\
 \overline\rho_j &\equiv A_{\mathrm{exp}}^4\rho_j,
 \quad 
 \overline n_\phi(\overline E,\eta)
 \equiv A_{\mathrm{exp}}^3 n_\phi(\overline E/A_{\mathrm{exp}},t).
 \label{eq:hard-normalized-conformal-variables}
\end{align}
The initial spectrum is $\overline n_\phi(\overline E,0)=n_{\phi,\mathrm{end}}^{(\mathrm{fit})}(\overline E)$ from Eq.~(\ref{eq:completion-cutoff-fit}), and $d\eta=dt/A_{\mathrm{exp}}$.
Since we neglect vacuum energy after the phase transition and all energy-carrying components remain relativistic, the expansion follows 
\begin{align}
 A_{\mathrm{exp}}&=1+H_{\mathrm{end}}\eta,
 \qquad t-t_{\mathrm{end}}=\eta+\tfrac12H_{\mathrm{end}}\eta^2.
 \label{eq:hard-expansion-time}
\end{align}

At fixed $\overline E$, redshifting the bath temperature and the scalar energy gives $\Gamma_y\propto A_{\mathrm{exp}}^{-1}\overline T_{\mathrm{b}}^{3/2}/\sqrt{\overline E}$.
This power of $A_{\mathrm{exp}}$ cancels against $dt=A_{\mathrm{exp}}d\eta$ in the optical depth.
Then Eq.~(\ref{eq:kinetic-streaming}) gives
\begin{align}
 \overline n_\phi(\overline E,\eta)
 &=n_{\phi,\mathrm{end}}^{(\mathrm{fit})}(\overline E)
 \exp\!\left[-\sqrt{\frac{E_{\mathrm{fit}}}{\overline E}}\,u_y(\eta)\right],
 \nonumber\\
 \frac{du_y}{d\eta}
 &=\Gamma_{y,\mathrm{inst}}\left(\frac{\overline T_{\mathrm{b}}}{T_{\mathrm{inst}}}\right)^{3/2},
 \qquad u_y(0)=0.
 \label{eq:scalar-survival-general-medium}
\end{align}
The dimensionless optical depth $u_y$ is the integrated conversion rate for a scalar of initial energy $E_{\mathrm{fit}}$.
Conservation of comoving energy closes the temperature evolution,
\begin{align}
 c_r\overline T_{\mathrm b}^4
 &=c_rT_{\mathrm{end}}^4+
 \int d\ln\overline E\,\overline E
 [\overline n_\phi(\overline E,0)-\overline n_\phi(\overline E,\eta)].
 \label{eq:temperature-feedback-integral}
\end{align}

Once the deposited energy exceeds the initial bath energy and before substantial scalar depletion, we obtain 
\begin{align}
 \frac{d(c_r\overline T_{\mathrm{b}}^4)}{d\eta}
 &\sim\rho_{\phi,\mathrm{end}}
 \frac{45\zeta(3/2)}{64\sqrt{\pi}}\frac{c_y\sqrt{c_q}\,y^2\alpha_g}{\sqrt{E_{\mathrm{fit}}}}
 \overline T_{\mathrm{b}}^{3/2},
 \label{eq:yukawa-heating-balance}\\
 \overline T_{\mathrm{b}}&\propto\eta^{2/5},
 \qquad
 T_{\mathrm{b}}\propto\frac{\eta^{2/5}}{1+H_{\mathrm{end}}\eta}.
 \label{eq:yukawa-heating-growth}
\end{align}
A bath with negligible initial energy can follow this heating law once it dominates transverse momentum diffusion.
For weak expansion the physical temperature grows as $(t-t_{\mathrm{end}})^{2/5}$, whereas at $H_{\mathrm{end}}\eta\gg1$ it decreases as $(t-t_{\mathrm{end}})^{-3/10}$.
After scalar conversion ends, the temperature redshifts as $a^{-1}$.
For $H_{\mathrm{end}}\gg\Gamma_{y,\mathrm{inst}}$, the maximal temperature after the phase transition is therefore given by 
\begin{align}
 T_{\mathrm{max}}\sim\max\left[
 T_{\mathrm{end}},\,
 T_{\mathrm{inst}}\left(\frac{\Gamma_{y,\mathrm{inst}}}{H_{\mathrm{end}}}\right)^{2/5}\right],
 \qquad H_{\mathrm{end}}\gg\Gamma_{y,\mathrm{inst}}.
 \label{eq:yukawa-maximum-temperature}
\end{align}
For $H_{\mathrm{end}}\ll \Gamma_{y,\mathrm{inst}}$, the bath can reach a temperature of order $T_{\mathrm{inst}}$.

For an initially dominant nonthermal component, we define the thermalization time $t_{\rm th}$ by $\rho_{\mathrm{nt}}(t_{\rm th})=\rho_{\mathrm{b}}(t_{\rm th})$.
In the fast-cascade limit, $\rho_{\mathrm{nt}}\simeq\rho_\phi$, so the bath carries half the conserved comoving energy at equality.
We denote the value of $\eta$ at $t_{\mathrm{th}}$ by $\eta_{\mathrm{th}}$.
This gives
\begin{align}
 T_{\mathrm{th}}&\equiv T_{\mathrm{b}}(t_{\mathrm{th}})
 =\frac{2^{-1/4}T_{\mathrm{inst}}}{1+H_{\mathrm{end}}\eta_{\mathrm{th}}},
 \nonumber\\
 t_{\mathrm{th}}-t_{\mathrm{end}}
 &=\eta_{\mathrm{th}}+\tfrac12 H_{\mathrm{end}}\eta_{\mathrm{th}}^2.
 \label{eq:estimate-bulk-time}
\end{align}
For $T_{\mathrm{end}}/T_{\mathrm{inst}} \ll 1$, 
since $u_y(\eta_{\mathrm{th}})=\mathcal{O}(1)$ and $\bar{T}_b \sim T_{\rm inst}$, 
Eq.~(\ref{eq:scalar-survival-general-medium}) gives $\Gamma_{y,\mathrm{inst}}\eta_{\mathrm{th}} = \mathcal{O}(1)$.

\begin{figure}[t]
 \centering
 \includegraphics[width=0.80\columnwidth]{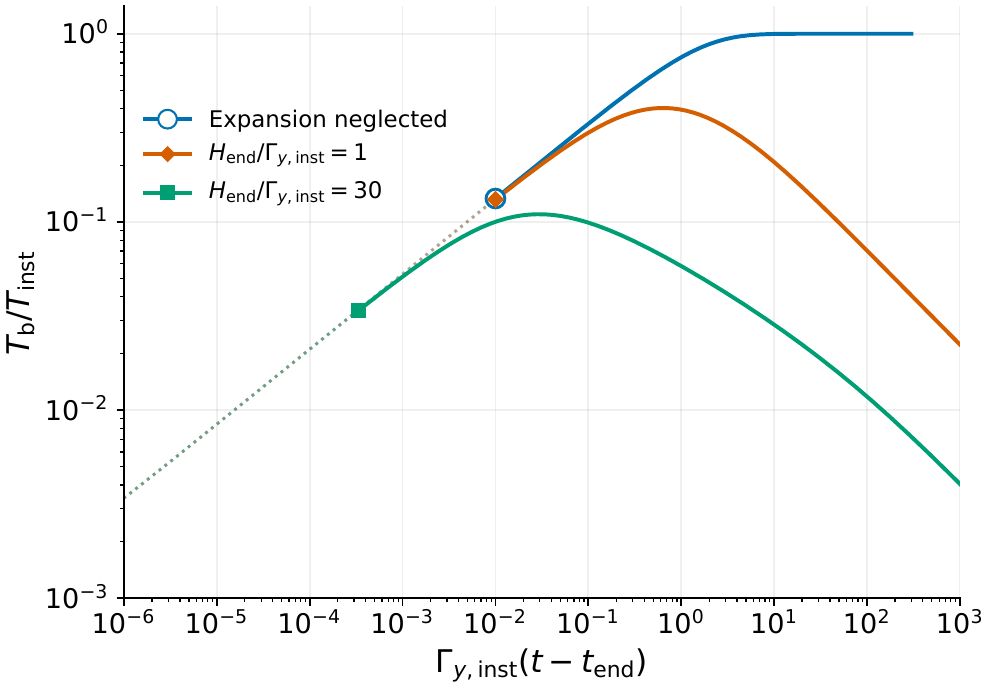}
 \caption{
 Temperature histories for
$H_{\mathrm{end}}/\Gamma_{y,\mathrm{inst}}=0,1,$ and $30$.
The markers indicate $t-t_{\mathrm{end}}=\beta^{-1}$, 
while the dotted curves represent auxiliary extensions. 
The curves approximate the physical history only at times well beyond these matching markers.
}
 \label{fig:temperature-histories}
\end{figure}

Figure~\ref{fig:temperature-histories} compares the temperature histories for
$H_{\mathrm{end}}/\Gamma_{y,\mathrm{inst}}=1$ and $30$ with a reference
calculation that neglects expansion.
We solve Eqs.~(\ref{eq:scalar-survival-general-medium}) and
(\ref{eq:temperature-feedback-integral}) with a small numerical seed,
$T_{\mathrm{seed}}/T_{\mathrm{inst}}=10^{-3}$, which should not be
identified with the physical completion temperature $T_{\mathrm{end}}$.
The resulting curves are auxiliary solutions rather than exact physical initial-value solutions at $t_{\mathrm{end}}$.
Their matching to the physical history involves a time offset of order $\beta^{-1}$, and the late-time approximation requires $t-t_{\mathrm{end}}\gg\beta^{-1}$.
This illustration applies to the regime in which heating during the
transition dominates over the redshifted pre-existing bath.

For the expanding curves, the markers denote
$t-t_{\mathrm{end}}=\beta^{-1}$ with $\beta/H_{\mathrm{end}}=100$.
The dotted curves preceding the markers are auxiliary continuations,
and uncertainties associated with the transition history remain of
order unity near the markers.
At sufficiently late times, the solutions become insensitive to the
small seed and approximate the physical post-transition temperature
evolution.
At fixed $H_{\mathrm{end}}/\Gamma_{y,\mathrm{inst}}$, varying
$\beta/H_{\mathrm{end}}$ shifts these matching points along the curves.
For the nonexpanding reference, we independently set
$\Gamma_{y,\mathrm{inst}}/\beta=0.01$.

After deposited energy exceeds the initial bath energy, the early heating follows $T_{\mathrm b}\propto(t-t_{\mathrm{end}})^{2/5}$.
For appreciable expansion, the temperature subsequently falls as $(t-t_{\mathrm{end}})^{-3/10}$ while conversion continues, approaching $(t-t_{\mathrm{end}})^{-1/2}$ after conversion ends.
For $H_{\mathrm{end}}=0$, the temperature approaches the plateau $T_{\mathrm{inst}}$.
As $H_{\mathrm{end}}/\Gamma_{y,\mathrm{inst}}$ increases,
the maximum temperature decreases, in accordance with
Eq.~(\ref{eq:yukawa-maximum-temperature}).
More generally, for sufficiently large $H_{\mathrm{end}}/\Gamma_{y,\mathrm{inst}}$ beyond the examples shown, instantaneous thermalization can
overestimate the maximum temperature reached after the phase
transition by several orders of magnitude.

\section{Nonthermal WIMP production from the cascade}
\label{sec:dark-matter}

We use the cascade distributions and temperature history of Sec.~\ref{sec:hard-scattering-estimates} to estimate nonthermal DM production.
Scattering of cascade particles can create massive pairs even when the bath temperature is below their mass~\cite{Harigaya:2014waa,Harigaya:2019tzu,Mukaida:2022bbo}.
This provides an additional contribution to DM production beyond that from high-energy scattering between particles in the incoming walls or particle shells~\cite{Baldes:2023cih,Ghoshal:2026pew}.
We consider a stable, self-conjugate WIMP $\chi$ with mass $m_\chi$ and odd $Z_2$ parity.
We assume diffusion dominated by the background plasma, rapid charged relaxation, and negligible DM energy density, as in Sec.~\ref{sec:hard-conformal-clock}.
The initial $\chi$ abundance and direct production from walls or scalar conversion are taken to be negligible.
Throughout production, $T_{\mathrm{max}}\ll m_\chi$ suppresses thermal pair creation.

\subsection{DM production rate during thermalization}
\label{sec:dm-production-rate}

We use the simple cross-section model for $\psi\bar\psi\to\chi\chi$,
\begin{align}
 \sigma_{\psi\bar\psi\to\chi\chi}(s)
 &=\frac{\alpha_\chi^2}{s}
 \Theta(s-4m_\chi^2), \qquad s=2pk(1-\mu),\qquad v_{\mathrm{rel}}=1-\mu.
 \label{eq:dm-cross-section}
\end{align}
Here $p$ and $k$ are the magnitudes of the two incoming physical momenta, $s$ is their center-of-mass energy squared, and $v_{\mathrm{rel}}$ is the relative flux factor for massless incoming particles.
The coupling $\alpha_\chi$ is a dimensionless weak interaction strength, $\mu$ is the cosine of the angle between the incoming momenta, and $\Theta$ is the step function.
The cross section is averaged over incoming internal states and includes the identical final-state factor.
The sharp threshold replaces the detailed mass dependence only for this illustrative calculation.

The number of $\chi$ particles produced per physical volume and time is
\begin{align}
 R_\chi(t)&=2\int d\ln p\,d\ln k\,
 \frac12\int_{-1}^1d\mu\,\sigma v_{\mathrm{rel}}
 \bigl[n_\psi^{(\mathrm{nt})}(p,t)n_{\bar\psi}^{(\mathrm{eq})}(k,t)+n_\psi^{(\mathrm{eq})}(p,t)n_{\bar\psi}^{(\mathrm{nt})}(k,t)\bigr],
 \label{eq:dm-mixed-source}
\end{align}
where the spectra $n_a(p,t)=\nu_a p^3 f_a(p,t)/(2\pi^2)$ are number densities per logarithmic momentum interval.
The angular integral averages the relative direction of the incoming particles, and the factor of two counts the produced pair.
This expression can be evaluated with the distributions of Sec.~\ref{sec:hard-scattering-estimates}.

For an analytic estimate, we approximate the bath occupations by $e^{-k/T_{\mathrm{b}}}$ and use $n_a^{(\mathrm{nt})}=r_a d p^{-1/2}$ from Eq.~(\ref{eq:cascade-stationary-spectrum}).
We assume the hierarchy 
\begin{align}
 T_{\mathrm{b}}\ll m_\chi,\qquad
 T_{\mathrm{b}}\ll\frac{m_\chi^2}{T_{\mathrm{b}}}\ll E_{\mathrm{fit}}/A_{\mathrm{exp}}.
 \label{eq:dm-threshold-hierarchy}
\end{align}
That is, we assume that the momentum $m_\chi^2/T_{\mathrm{b}}$ lies in the stationary scaling range, sufficiently below the injection region.
The angular average of Eq.~(\ref{eq:dm-cross-section}) is
\begin{align}
 \frac12\int_{-1}^1d\mu\,\sigma v_{\mathrm{rel}}
 &=\frac{\alpha_\chi^2}{2pk}
 \left(1-\frac{m_\chi^2}{pk}\right)\Theta(pk-m_\chi^2).
 \label{eq:dm-angular-average}
\end{align}
The remaining integrals give
\begin{align}
 R_\chi&\simeq
 \frac{(\nu_{\bar\psi}r_\psi+\nu_\psi r_{\bar\psi})\alpha_\chi^2d}
 {2\pi^2}
 \int_0^\infty dk\,k e^{-k/T_{\mathrm{b}}}
\int_{m_\chi^2/k}^\infty dp\,p^{-5/2}
 \left(1-\frac{m_\chi^2}{pk}\right)
 \nonumber\\
 &=\frac{(\nu_{\bar\psi}r_\psi+\nu_\psi r_{\bar\psi})}
 {4\pi^{3/2}}\,
 \frac{\alpha_\chi^2d\,T_{\mathrm{b}}^{7/2}}{m_\chi^3}
 \nonumber\\
 &=C_\chi\frac{\alpha_\chi^2}{\alpha_g^2}
 \frac{q_y T_{\mathrm{b}}^2}{m_\chi^3},
 \label{eq:dm-cascade-rate}\\
 C_\chi&\equiv
 \frac{(\nu_{\bar\psi}r_\psi+\nu_\psi r_{\bar\psi})}
 {4\pi^{3/2}c_{\mathrm{flux}}\sqrt{c_q}}.
 \label{eq:dm-rate-coefficient}
\end{align}
The last equality uses Eqs.~(\ref{eq:cascade-flux-normalization}) and (\ref{eq:yukawa-bath-rate}).
The dimensionless coefficient $C_\chi$ contains the species fractions and cascade normalization, which require the coupled splitting kernels for a quantitative prediction.

The integral is dominated by $p\sim m_\chi^2/T_{\mathrm{b}}$, rather than the highest-energy primaries, reproducing the parametric estimate of Ref.~\cite{Harigaya:2014waa}.
The cancellation of the explicit injection scale holds only while Eq.~(\ref{eq:dm-threshold-hierarchy}) is satisfied.
The LPM effect enters through the cascade residence time and hence its amplitude $d$.
At the relevant threshold, the ratio of the pair-production rate per hard particle to $\Gamma_g$ is parametrically $(\alpha_\chi^2/\alpha_g^2)T_{\mathrm{b}}/m_\chi\ll1$, consistent with neglecting its effect on the cascade.

\subsection{DM abundance}
\label{sec:dm-abundance}

The physical DM number density $n_\chi$ satisfies
\begin{align}
 \dot n_\chi+3Hn_\chi&=R_\chi-\langle\sigma_{\mathrm{ann}}v\rangle n_\chi^2.
 \label{eq:dm-number-balance}
\end{align}
Here the annihilation rate is averaged over the actual $\chi$ distribution.
We neglect this term, assuming $n_\chi\langle\sigma_{\mathrm{ann}}v\rangle\ll H$ during and after production.
The coupling and the $\chi$ abundance are also assumed to be sufficiently small that DM production does not appreciably affect the charged-particle cascade or the heating rate.
The final yield $Y_\chi\equiv n_\chi/s_{\mathrm{b}}$, where $s_{\mathrm{b}}=2\pi^2g_{*s}T_{\mathrm{b}}^3/45$ is the bath entropy density, is then
\begin{align}
 Y_\chi&=\frac{1}{s_{\mathrm{inst}}}
 \int_{t_{\mathrm{end}}}^\infty dt\,A_{\mathrm{exp}}^3(t)R_\chi(t),
 \label{eq:dm-comoving-yield}
\end{align}
where
\begin{align}
 s_{\mathrm{inst}}
 &\equiv\frac{2\pi^2}{45}g_{*s}T_{\mathrm{inst}}^3
 \nonumber\\
 &=\lim_{t\to\infty}s_{\mathrm b}(t)A_{\mathrm{exp}}^3(t).
\end{align}
We take $g_*$ and the entropy degrees of freedom $g_{*s}$ to be constant and assume no entropy production after scalar conversion.
The temperature $T_{\mathrm{inst}}$ and scale factor $A_{\mathrm{exp}}$ are given in Eqs.~(\ref{eq:relaxation-normalizations}) and (\ref{eq:hard-normalized-conformal-variables}).
Thus $s_{\mathrm{inst}}$ is the final comoving entropy density with $A_{\mathrm{exp}}(t_{\mathrm{end}})=1$.

Substituting Eq.~(\ref{eq:dm-cascade-rate}) into Eq.~(\ref{eq:dm-comoving-yield}), we obtain 
\begin{align}
 Y_\chi&\simeq C_\chi\frac{\alpha_\chi^2}{\alpha_g^2}
 \frac{1}{s_{\mathrm{inst}}m_\chi^3}
 \int_{t_{\mathrm{end}}}^\infty dt\,A_{\mathrm{exp}}^3 q_y T_{\mathrm{b}}^2
 \nonumber\\
 &=C_\chi\frac{\alpha_\chi^2}{\alpha_g^2}
 \frac{c_r}{s_{\mathrm{inst}}m_\chi^3}
 \int_{0}^\infty d\eta\,
 \frac{\overline T_{\mathrm{b}}^2}{A_{\mathrm{exp}}^3}
 \frac{d\overline T_{\mathrm{b}}^4}{d\eta}
 \nonumber\\
 &\simeq\frac{C_\chi}{2}\frac{g_*}{g_{*s}}
 \frac{\alpha_\chi^2}{\alpha_g^2}\frac{T_{\mathrm{inst}}^3}{m_\chi^3}
 \begin{cases}
 1-(T_{\mathrm{end}}/T_{\mathrm{inst}})^6,
 &H_{\mathrm{end}}\eta_{\mathrm{th}}\ll1,\\
 0.783\,(\Gamma_{y,\mathrm{inst}}/H_{\mathrm{end}})^{12/5},
 &H_{\mathrm{end}}\eta_{\mathrm{th}}\gg1.
 \end{cases}
 \label{eq:dm-yield-feedback}
\end{align}
In the second line, we have used
$d(c_r\overline T_{\mathrm{b}}^4)/d\eta=A_{\mathrm{exp}}^5 q_y$.
In the strong-expansion limit, we evaluate the integral using
the heating law in Eq.~(\ref{eq:yukawa-heating-growth}),
neglecting depletion of the scalar population and assuming
$T_{\mathrm{end}}/T_{\mathrm{inst}}\ll
(\Gamma_{y,\mathrm{inst}}/H_{\mathrm{end}})^{2/5}$.
The above estimates are valid provided that the threshold
hierarchy in Eq.~(\ref{eq:dm-threshold-hierarchy}) is satisfied
during the epoch that dominates DM production.
Note that, before substantial scalar depletion, the product
of the redshifted injection scale and the bath temperature
is given by
$(E_{\mathrm{fit}}/A_{\mathrm{exp}})T_{\mathrm{b}}(t)
=E_{\mathrm{fit}}\overline T_{\mathrm{b}}/A_{\mathrm{exp}}^2$.
Cosmic expansion can therefore shift the production threshold
into the suppressed high-energy tail of the spectrum, even
as the comoving bath temperature increases.

When $H_{\mathrm{end}}\eta_{\mathrm{th}}\ll1$, we may set $A_{\mathrm{exp}}\simeq1$ during deposition and integrate from $T_{\mathrm{end}}$ to $T_{\mathrm{inst}}$,
\begin{align}
 \frac{\rho_\chi}{s_{\mathrm{b}}}=m_\chi Y_\chi
 &\simeq\frac{C_\chi}{2}\frac{g_*}{g_{*s}}
 \frac{\alpha_\chi^2}{\alpha_g^2}
 \frac{T_{\mathrm{inst}}^3}{m_\chi^2}
 \left[1-\left(\frac{T_{\mathrm{end}}}{T_{\mathrm{inst}}}\right)^6\right].
 \label{eq:dm-weak-expansion-yield}
\end{align}
The scaling $\rho_\chi/s_{\mathrm{b}}\propto T_{\mathrm{inst}}^3/m_\chi^2$ agrees with Refs.~\cite{Harigaya:2014waa,Mukaida:2022bbo}, although their inflaton-dominated expansion and injection history differ from ours.
The Yukawa coupling controls the conversion timescale
but drops out of the final abundance in this limit,
provided that all the scalar energy is eventually
converted into the charged sector.
For illustration, $g_*=g_{*s}$ and $T_{\rm end} \ll T_{\rm inst}$ give
\begin{align}
 \frac{\rho_\chi}{s_{\mathrm{b}}}
 &\simeq0.50\,\mathrm{eV}
 \left(\frac{C_\chi}{10^{-2}}\right)
 \left(\frac{\alpha_\chi}{10^{-2}}\right)^2
 \left(\frac{0.1}{\alpha_g}\right)^2 \left(\frac{T_{\mathrm{inst}}}{10\,\mathrm{GeV}}\right)^3
 \left(\frac{10\,\mathrm{TeV}}{m_\chi}\right)^2.
 \label{eq:dm-yield-example}
\end{align}
This benchmark is comparable to the observed DM density $\rho_{\mathrm{DM}}/s\simeq0.44\,\mathrm{eV}$~\cite{Planck:2018vyg}.

When $H_{\mathrm{end}}\eta_{\mathrm{th}}\gg1$, the factor $A_{\mathrm{exp}}^{-3}$ in Eq.~(\ref{eq:dm-yield-feedback}) suppresses late production.
In the bath-dominated heating regime of Eq.~(\ref{eq:yukawa-heating-growth}), $\overline T_{\mathrm{b}}\propto\eta^{2/5}$ makes the integrand scale as $\eta^{7/5}(1+H_{\mathrm{end}}\eta)^{-3}$.
Production then peaks at $\eta\sim H_{\mathrm{end}}^{-1}$ and the abundance scales as $(\Gamma_{y,\mathrm{inst}}/H_{\mathrm{end}})^{12/5}$ relative to the weak-expansion estimate, up to a numerical coefficient.

\section{GW spectra with sudden and smooth damping}
\label{sec:phenomenological-gw}

We investigate how the thermalization of scalar particles and their daughter particles affects the GW spectrum. Since splittings are nearly collinear, the daughter particles largely retain the momentum directions of their parents. The anisotropic stress inherited from the bubble walls is therefore expected to persist until efficient elastic scatterings isotropize the particle distribution at energies near the thermal scale. 
Because the charged cascade relaxes rapidly compared with scalar conversion, LPM-suppressed scalar splitting is the bottleneck. 
The isotropization time can therefore be approximated by the scalar energy-conversion time~\cite{Strumia:2026uvz}. 
We approximate this isotropization by a sharp cutoff at a common physical time $t_{\mathrm{off}}$ for all collision domains,%
\footnote{
In Ref.~\cite{Strumia:2026uvz}, the decay of the anisotropic
stress is described relative to the collision time of each
wall element.
In the regime considered here, most bubble collisions occur before
the hard particles lose a significant fraction of their energy.
As the splitting optical depth accumulates predominantly
at later times as the thermal bath evolves, the lower limit
of the optical-depth integral can be replaced by a common
reference time with little error.
For a given redshifted energy, the effective stopping time
is then nearly independent of the individual collision times.
}
and compare this prescription with a smooth damping model in which the anisotropic stress is proportional to the residual comoving scalar energy.
In the numerical comparison, the cutoff is set at the thermalization time defined in Sec.~\ref{sec:hard-conformal-clock}.

The dependence of the GW spectrum on the lifetime of the post-collision source has been studied using phenomenological damping functions~\cite{Jinno:2017fby}. Here, we use the energy-transfer history obtained from our thermalization analysis to model the decay of the anisotropic stress.

We compare tensor responses to the specified shell stress, neglecting the gravitational response of the particles themselves.
The calculation includes only the wall-derived free-streaming component and excludes subsequent fluid sources.
The scalar spectrum fixes its initial energy budget, while the spatial and angular stress correlations require an additional model.
We adopt the thin-shell propagation picture of Ref.~\cite{Strumia:2026uvz}, with cosmic expansion included through the tensor Green function~\cite{Yamada:2025cfr}.
The phase transition is taken to complete rapidly compared with $H_{\mathrm{end}}^{-1}$, while the subsequent GW source may last much longer.

\subsection{GW spectrum in an expanding background}
\label{sec:gw-common-shutdown}

We choose the scale-factor normalization $a_{\mathrm{end}}=1$ in this section.
Then $\eta=\tau-\tau_{\mathrm{end}}$, and the comoving wave number $k$ equals the physical wave number at the end of the phase transition. 

We denote the transverse-traceless part of the shell anisotropic stress by $\Pi_{ij}^{\mathrm{TT}}$.
We multiply the freely propagating shell stress by a common time-dependent factor for all domains,
\begin{align}
 \Pi_{ij}^{\mathrm{TT}}(\boldsymbol k,\eta)
 &=\Theta(\eta) W(\eta)\Pi_{ij,\mathrm{bulk}}^{\mathrm{TT}}(\boldsymbol k,\eta),
 \nonumber\\
 W(\eta)&=
 \begin{cases}
 \Theta(\eta_{\mathrm{off}}-\eta),&\text{sudden shutdown},\\
 S_\phi(\eta),&\text{smooth damping}.
 \end{cases}
 \label{eq:gw-step-source}
\end{align}
Here $S_\phi$ is the residual fraction of comoving scalar energy, and $\Pi_{ij,\mathrm{bulk}}^{\mathrm{TT}}$ includes shell propagation and cosmological redshift, and $\Theta$ is the step function.
In the sudden-shutdown model, the anisotropic stress is
switched off instantaneously at conformal time
$\eta_{\mathrm{off}}$, corresponding to the physical time
$t_{\mathrm{off}}$ given by
\begin{align}
 t_{\mathrm{off}}-t_{\mathrm{end}}
 &=\eta_{\mathrm{off}}+\frac12H_{\mathrm{end}}\eta_{\mathrm{off}}^2.
 \label{eq:gw-physical-shutdown}
\end{align}
In the smooth model, the residual scalar energy fraction is
\begin{align}
 S_\phi(\eta)
 &\equiv\frac{\overline\rho_\phi(\eta)}{\rho_{\phi,\mathrm{end}}}
 =\frac{1}{\rho_{\phi,\mathrm{end}}}
 \int d\ln\overline E\,\overline E\,
 n_{\phi,\mathrm{end}}^{(\mathrm{fit})}(\overline E)
 e^{-u_y(\eta)\sqrt{E_{\mathrm{fit}}/\overline E}},
 \label{eq:gw-survival-window}\\
 \frac{dS_\phi}{d\eta}
 &=-\frac{a^5(\eta)q_y(\eta)}{\rho_{\phi,\mathrm{end}}},
 \qquad S_\phi(0)=1 .
 \label{eq:gw-survival-balance}
\end{align}
The spectrum and the optical depth are given by Eqs.~(\ref{eq:completion-cutoff-fit}) and (\ref{eq:scalar-survival-general-medium}), and the second equation follows from Eq.~(\ref{eq:scalar-energy-balance}).
We assume that the charged cascade relaxes rapidly, so $\overline\rho_\phi$ approximates the nonthermal energy.
The smooth model also assumes that each domain retains its angular pattern and that its quadrupole amplitude falls in proportion to this energy.%
\footnote{
If $A_\lambda$ is the initial quadrupole amplitude and $S_\lambda$ the surviving energy fraction in collision domain $\lambda$, the stress power generally involves $\langle A_\lambda^2S_\lambda(\eta)S_\lambda(\eta')\rangle$.
It need not equal $\langle A_\lambda^2\rangle S_\phi(\eta)S_\phi(\eta')$ because domain energies, boosts, anisotropies, and lifetimes can be correlated.
In the present paper, we simply impose a common survival history $S_\lambda=S_\phi$ in the toy model as an additional statistical assumption.
}

We denote the tensor metric perturbation by $h_{ij}$.
With the metric convention $g_{ij}=a^2(\delta_{ij}+2h_{ij})$, its evolution equation is
\begin{align}
 \overline h_{ij}''+k^2\overline h_{ij}
 &=8\pi G a^3\Pi_{ij}^{\mathrm{TT}},
 \qquad\overline h_{ij}\equiv ah_{ij}.
 \label{eq:gw-tensor-equation}
\end{align}
The term $-a''\overline h_{ij}/a$ vanishes for the expansion law in Eq.~(\ref{eq:hard-expansion-time}).
The retarded Green function is therefore $\sin[k(\eta-\eta')]/k$, including for modes outside the horizon during emission.%
\footnote{
Free-streaming particles develop additional anisotropic stress in response to tensor perturbations~\cite{Weinberg:2003ur,Hook:2020phx}.
For a substantial free-streaming energy fraction, this response can suppress superhorizon evolution and alter the normalization, intermediate low-$k$ behavior, and logarithmic lifetime dependence obtained below, particularly for $k\lesssim H_{\mathrm{end}}$.
A coupled tensor Boltzmann calculation including conversion and isotropization is left for future work.
}
The unequal-time power of the undamped shell stress is defined by
\begin{align}
 &\left\langle \sum_{ij} \Pi_{ij,\mathrm{bulk}}^{\mathrm{TT}}(\boldsymbol k,\eta)
 \Pi_{ij,\mathrm{bulk}}^{\mathrm{TT}*}(\boldsymbol k',\eta')\right\rangle
 =(2\pi)^3\delta^{(3)}(\boldsymbol k-\boldsymbol k')
 P_\Pi(k;\eta,\eta').
 \label{eq:gw-stress-power}
\end{align}
Here $k=|\boldsymbol k|$, and the angle brackets denote an ensemble average over the source.
The Fourier convention is $\Pi(\boldsymbol k)=\int d^3x\,e^{-i\boldsymbol k\cdot\boldsymbol x}\Pi(\boldsymbol x)$.
After the source has become negligible and the mode is well inside the horizon, the oscillation-averaged spectrum is (see, e.g., Ref.~\cite{Yamada:2025cfr})
\begin{align}
 \Omega_{\mathrm{GW}}(k)
 &\equiv\frac{1}{\rho_{\mathrm{tot}}}\frac{d\rho_{\mathrm{GW}}}{d\ln k}
 \nonumber\\
 &=\frac{2Gk^3}{\pi\rho_{\mathrm{tot,end}}}
 \int_0^\infty d\eta
 \int_0^\infty d\eta'\,
 a^3(\eta)a^3(\eta')W(\eta)W(\eta')
 \cos[k(\eta-\eta')]P_\Pi(k;\eta,\eta').
 \label{eq:gw-expanding-master}
\end{align}
Here, $\rho_{\mathrm{GW}}$ is the GW energy density and
$\rho_{\mathrm{tot,end}}$ is the total energy density at the
end of the phase transition.
We have used $a^4\rho_{\mathrm{tot}}=\rho_{\mathrm{tot,end}}$.
When $H_{\mathrm{end}}\eta_{\mathrm{off}}$ is not negligible,
cosmic expansion during GW production affects both the
source term and the time integrals.

\subsection{Quadrupolar thin-shell source}
\label{sec:gw-shell-benchmark}

To illustrate the effects of a finite source lifetime and cosmic expansion on the low-$k$ spectrum, we adopt a toy model of independent quadrupolar shells, motivated by the particle-source calculation of Ref.~\cite{Inomata:2024rkt}.
Although this model does not capture the propagation
directions or spatial correlations of the outgoing wall
pulses, it allows us to compare the two damping models
at low $k$ in a simplified setting.

In this simplified model, we assume that independent collision domains
are uniformly distributed with a physical number density
$R_*^{-3}$ at the end of the phase transition, where $R_*$
denotes their characteristic separation and is also taken
to be the initial shell radius.
Each domain produces an outgoing shell with a comoving
radius $R_*+\eta$, in coordinates normalized at the end
of the phase transition.
The undamped shell energy per unit solid angle in the
direction $\widehat{\boldsymbol n}$ is given by
\begin{align}
 \frac{dE_{\mathrm{dom}}}{d\Omega}(\eta,\widehat{\boldsymbol n})
 &=\frac{\rho_{\phi,\mathrm{end}}R_*^3}{4\pi a(\eta)}
 \left[1+\epsilon_{\mathrm{an}}
 P_2(\widehat{\boldsymbol n}\cdot\widehat{\boldsymbol s})\right],
 \nonumber\\
 P_2(z)&=\frac{3z^2-1}{2},\qquad0\leq\epsilon_{\mathrm{an}}\leq1.
 \label{eq:gw-shell-angular-energy}
\end{align}
The unit vector $\widehat{\boldsymbol n}$ denotes the
propagation direction, and the symmetry axis
$\widehat{\boldsymbol s}$ is independently drawn from
an isotropic distribution for each domain.
The coefficient $\epsilon_{\mathrm{an}}$ sets the quadrupole anisotropy, and $P_2$ is the second
Legendre polynomial.
The energy per unit solid angle is nonnegative and
integrates to $\rho_{\phi,\mathrm{end}}R_*^3/a$,
reproducing the mean initial energy density
$\rho_{\phi,\mathrm{end}}$ at $a=1$.
The monopole component does not contribute to the
transverse-traceless source.
The initial energy density can be obtained from
Eq.~(\ref{eq:post-collision-number-spectrum}), whereas
$R_*$ and $\epsilon_{\mathrm{an}}$ are additional
geometric parameters of the model.

We use polarizations $A=+,{\times}$ with tensors $e_{ij}^A$ satisfying $e_{ij}^Ae_{ij}^{A^\prime}=2\delta_{AA^\prime}$ and projection $\Pi_A=e_{ij}^A\Pi_{ij}^{\mathrm{TT}}/2$.
For a domain centered at $\boldsymbol x_{\mathrm{dom}}$, the Fourier-space stress is the angular integral of the radial momentum flux, projected onto the polarization tensor,
\begin{align}
 \Pi_{A,\mathrm{dom}}(\boldsymbol k,\eta)
 &=\frac{e_{ij}^A}{2a^3}\int d\Omega\,\widehat n_i\widehat n_j
 \frac{dE_{\mathrm{dom}}}{d\Omega}
 e^{-i\boldsymbol k\cdot[\boldsymbol x_{\mathrm{dom}}+(R_*+\eta)\widehat{\boldsymbol n}]}.
\end{align}
The quadrupole in Eq.~(\ref{eq:gw-shell-angular-energy}) then gives
\begin{align}
 \Pi_{A,\mathrm{dom}}(\boldsymbol k,\eta)
 &=\frac{3\epsilon_{\mathrm{an}}\rho_{\phi,\mathrm{end}}R_*^3}{2a^4}
 e_{ij}^As_i s_j\,e^{-i\boldsymbol k\cdot\boldsymbol x_{\mathrm{dom}}}\,
 \frac{j_2[k(R_*+\eta)]}{[k(R_*+\eta)]^2}.
 \label{eq:gw-shell-polarization}
\end{align}
The function $j_2$ is the spherical Bessel function of order two.
Averaging over the random axis gives
\begin{align}
 \left\langle\sum_A(e_{ij}^As_i s_j)^2\right\rangle&=\frac{8}{15}.
\end{align}
Combining this average with the domain density and Eq.~(\ref{eq:gw-expanding-master}) gives
\begin{align}
 \Omega_{\mathrm{GW}}(k)
 &=\epsilon_{\mathrm{an}}^2
 \left(\frac{\rho_{\phi,\mathrm{end}}}{\rho_{\mathrm{tot,end}}}\right)^2
 (H_{\mathrm{end}}R_*)^2\Delta_{\mathrm{GW}}(k),
 \label{eq:gw-shell-normalization}\\
 \Delta_{\mathrm{GW}}(k)
 &=\frac{9}{5\pi^2}(kR_*)^3
 \left|\int_0^\infty\frac{d\eta}{R_*}W(\eta)
 \frac{e^{ik\eta}}{1+H_{\mathrm{end}}\eta}
\,\frac{j_2[k(R_*+\eta)]}{[k(R_*+\eta)]^2}\right|^2.
 \label{eq:gw-shell-spectrum}
\end{align}
The dimensionless function $\Delta_{\mathrm{GW}}$ specifies the spectral shape and its amplitude in this statistical shell model.

For sudden shutdown, the deep infrared and an intermediate long-lived limit are
\begin{align}
 \Delta_{\mathrm{GW}}(k)\simeq
 \begin{cases}
 \displaystyle\frac{(kR_*)^3}{125\pi^2}
 \left[\frac{\ln(1+H_{\mathrm{end}}\eta_{\mathrm{off}})}
 {H_{\mathrm{end}}R_*}\right]^2,
 &k(R_*+\eta_{\mathrm{off}})\ll1,\\[8pt]
 \displaystyle\frac{kR_*}{80\pi^2},
 &\begin{gathered}R_*\ll k^{-1}\ll\eta_{\mathrm{off}},\\H_{\mathrm{end}}\ll k.\end{gathered}
 \end{cases}
 \label{eq:gw-shell-asymptotes}
\end{align}
Equation~(\ref{eq:gw-shell-spectrum}) also applies between these asymptotic ranges, including the range $\eta_{\mathrm{off}}^{-1}\lesssim k\lesssim H_{\mathrm{end}}$ for a long-lived source.
The first line shows the causal $k^3$ limit with a logarithmic dependence on the source lifetime once expansion matters.
In the second line, expansion is negligible during the effective emission interval, reproducing a $k^1$ range of a persistent source~\cite{Jinno:2017fby,Strumia:2026uvz}.

In the low-wavenumber limit, Eq.~(\ref{eq:gw-shell-spectrum})
reduces to
\begin{align}
 \Delta_{\mathrm{GW}}(k)\underset{k\to0}{\simeq}
 \frac{(kR_*)^3}{125\pi^2}
 \left[\int_0^\infty\frac{d\eta}{R_*}
 \frac{W(\eta)}{1+H_{\mathrm{end}}\eta}\right]^2.
 \label{eq:gw-window-infrared}
\end{align}
The amplitude of the $k^3$ spectrum is thus determined
by the square of the redshift-weighted time integral
of the surviving anisotropic stress.

\subsection{Numerical comparison of damping histories}
\label{sec:gw-thermalization-benchmarks}

For the numerical illustration, we take
$H_{\mathrm{end}}R_*=10^{-2}$
and $\epsilon_{\rm an}=1$.
We take $T_{\mathrm{end}}/T_{\mathrm{inst}}=0.1$ and assume that the scalar quanta and the interacting bath account for the total energy at completion.
To compare the two damping models, we set $\eta_{\mathrm{off}}=\eta_{\mathrm{th}}$, where $\eta_{\mathrm{th}}$ is the thermalization time defined in Sec.~\ref{sec:hard-conformal-clock} by $\rho_{\mathrm{nt}}=\rho_{\mathrm{b}}$.
For these initial conditions,
Eqs.~(\ref{eq:scalar-survival-general-medium}) and
(\ref{eq:temperature-feedback-integral}) yield
$\Gamma_{y,\mathrm{inst}}\eta_{\mathrm{th}}\simeq1.59$.
We vary $\Gamma_{y,\mathrm{inst}}/H_{\mathrm{end}}$ to
obtain $H_{\mathrm{end}}\eta_{\mathrm{th}}=1,10,100$.

\begin{figure*}[t]
 \centering
 \includegraphics[width=0.80\textwidth]{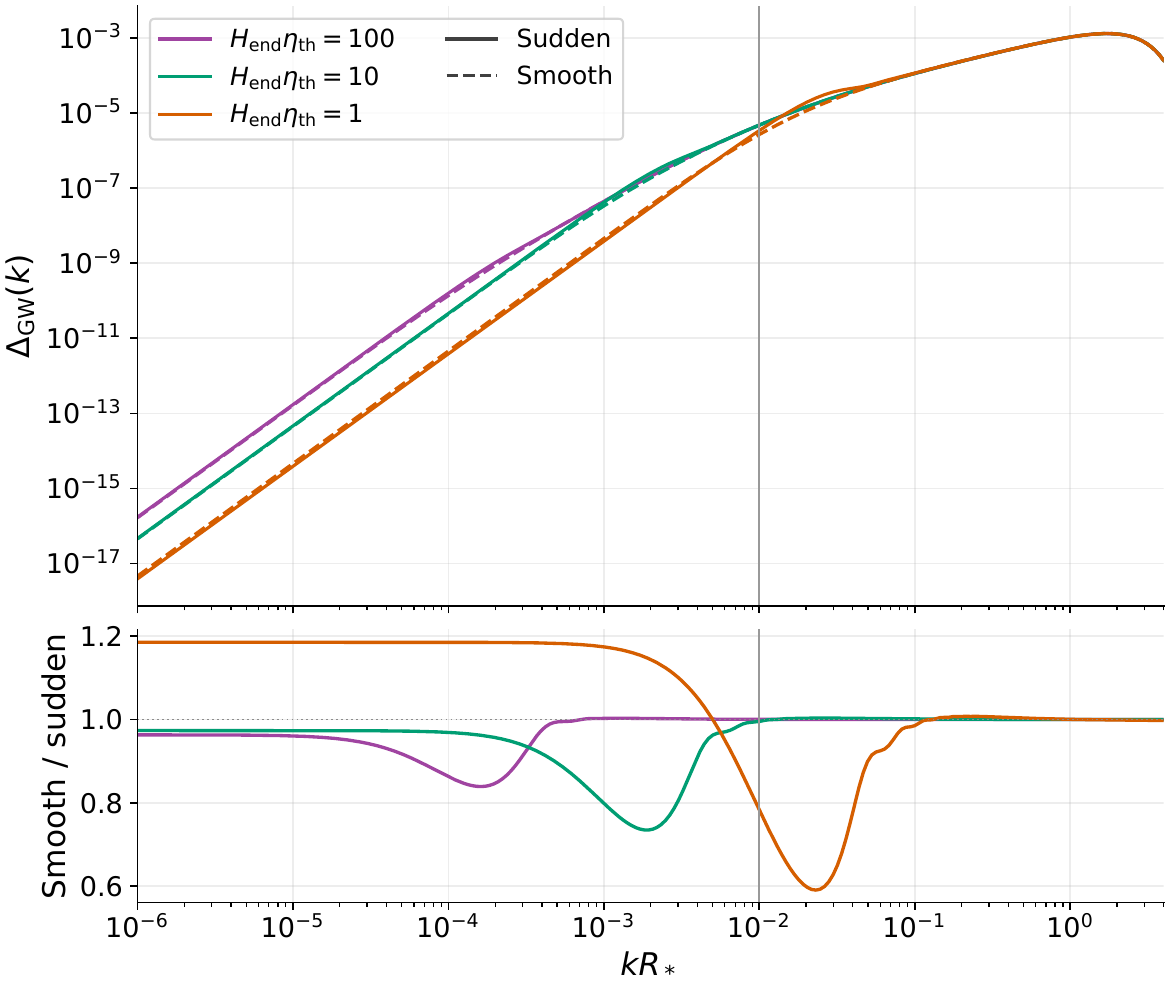}
 \caption{GW spectra for sudden shutdown (solid) and smooth damping (dashed) in the quadrupolar shell model.
 For each color, the sudden shutdown occurs at the conformal thermalization time of the corresponding smooth source.
 The initial bath temperature is $T_{\mathrm{end}}/T_{\mathrm{inst}}=0.1$.
 The lower panel shows the ratio of the two spectra, and the vertical line marks $k=H_{\mathrm{end}}$.
 The comparison uses a specified shell stress without particle gravitational response and excludes subsequent fluid sources.
 }
 \label{fig:gw-common-shutdown}
\end{figure*}

As shown in Fig.~\ref{fig:gw-common-shutdown}, the ratio
of the smooth-damping to sudden-shutdown spectra approaches
$1.19$, $0.973$, and $0.963$ in the infrared for
$H_{\mathrm{end}}\eta_{\mathrm{th}}=1,10,100$, respectively.
For shorter lifetimes, the residual stress beyond the
thermalization time enhances the time integral in
Eq.~(\ref{eq:gw-window-infrared}).
As cosmic expansion becomes more significant, the factor
$1/(1+H_{\mathrm{end}}\eta)$ suppresses the contribution
from the late-time tail, making the stress decay before
the thermalization time relatively more important.

\section{Conclusion and Discussion}
\label{sec:conclusion}

In this work, we have investigated the thermalization process following a first-order phase transition involving runaway bubble walls. Collisions of runaway bubbles produce scalar particles with energies far above the temperature of the ambient plasma. The subsequent thermalization of these highly energetic particles in a dilute thermal bath is nontrivial. The dominant mechanism for energy degradation is inelastic scattering and the associated particle splitting. Since the daughter particles produced in high-energy splittings are nearly collinear, quantum interference between successive scatterings leads to the LPM suppression of the splitting rate~\cite{Landau:1953um,Landau:1953gr,Migdal:1956tc}. Taking this effect into account, we have studied how energy is transferred from the initially produced hard particles to softer particles and how their energy spectra evolve. While this process is closely related to thermalization after inflation~\cite{Harigaya:2013vwa,Mukaida:2015ria,Drees:2021lbm,Drees:2022vvn,Mukaida:2022bbo,Mukaida:2024jiz}, the initial energy spectrum and its production mechanism are substantially different in the case of bubble collisions.

We first determined the initial scalar number spectrum by combining the statistical distribution of bubble collisions with the spectrum generated in each collision.
For an exponential nucleation rate in the limit of negligible cosmic expansion, the number spectrum per logarithmic energy interval is approximately flat for $m\ll E\ll E_*$ and has a stretched-exponential high-energy tail, $\exp[-2\sqrt{\pi E/E_*}]$, multiplied by a power-law prefactor, where $E_*$ is defined in \eq{eq:benchmark-energy-scale}.
We also derived the spectrum including cosmic expansion and found that the numerical spectra can be approximately described by the same energy-normalized shape with a rescaled characteristic energy $E_{\mathrm{fit}}$.

Using this initial spectrum, we then investigated the subsequent evolution of the particle distribution. As a representative particle physics model, we considered scalar particles without gauge interactions that split into gauge-charged fermions through a Yukawa interaction. When the Yukawa coupling is sufficiently weak, the energy stored in the scalar particles is transferred to the thermal plasma over a timescale much longer than the duration of the phase transition. In contrast, the charged fermions produced by scalar splitting rapidly lose energy through gauge-mediated splittings, eventually reaching energies of order the plasma temperature and approaching thermal equilibrium. Even in this regime, the fermion energy spectrum is nontrivial, as it is determined by the competition between continuous injection from the scalar particles and subsequent gauge-mediated splittings. We estimated this nonequilibrium spectrum at the order-of-magnitude level by incorporating these processes. 

Although the Universe expands as in a radiation-dominated era after the completion of the phase transition, the temperature of the background plasma does not simply scale as the inverse scale factor, owing to the continuous energy transfer from the nonthermal sector.
We determined the resulting temperature evolution and, in particular, the maximum temperature reached after the phase transition.
These results may be useful for assessing the possibility of symmetry restoration due to reheating after the phase transition, as well as the thermal production of DM.

Our results have several applications beyond the characterization of the GW spectrum.
In particular, the nonequilibrium distribution of energetic charged fermions provides an important input for nonthermal DM production~\cite{Harigaya:2014waa,Mukaida:2022bbo}.
Using an illustrative scattering cross section, we estimated the nonthermal WIMP yield from scatterings between energetic cascade particles and the ambient thermal plasma, and showed that the resulting abundance can be comparable to the observed DM density.

We also investigated the implications of the delayed thermalization process for GW production.
Although energetic particles lose energy through successive collinear splittings, these processes do not immediately isotropize their momentum distribution.
Consequently, the anisotropic stress inherited from the expanding bubble walls is expected to persist until the particle energies become sufficiently low for large-angle deflections, induced by elastic scatterings, to become effective~\cite{Strumia:2026uvz}.
Motivated by this observation, we determined the time evolution of the energy fraction remaining in the hard particle population and investigated its impact on the GW spectrum using a phenomenological model in which the anisotropic stress decreases in proportion to this fraction.
Including cosmic expansion, we found that when the thermalization timescale becomes longer than the Hubble timescale, the resulting GW spectrum develops a characteristic wavenumber dependence at low frequencies.

The GW calculation presented here compares tensor responses to a specified shell stress for the wall-derived free-streaming component, neglecting particle gravitational response and subsequent fluid sources.
This toy model illustrates how prolonged anisotropic stress and cosmic expansion modify the low-wavenumber behavior.
A more realistic treatment requires a self-consistent description of the energy and momentum distributions following collisions of runaway bubble walls, including the possibility that the walls pass through one another and continue propagating after collision.
Developing such a description, through analytical approaches or numerical simulations, and evaluating the resulting GW spectrum remain important directions for future work.

\paragraph{Note added.}
During the final preparation of this manuscript, we became aware of Ref.~\cite{Chiang:2026jfr}, which studies gravitational DM production from runaway bubble collisions.
Its Supplemental Material also discusses first-collision statistics including oblique incidence and estimates gravitational DM production through hard--soft scattering during thermalization.
The present work analyzes the LPM-controlled cascade and the temperature evolution of the bath, and evaluates WIMP production through scattering between cascade particles and the bath.

\appendix

\section{Derivation of the energy conversion kernel}
\label{app:conversion-kernel}

In this Appendix, we derive the tanh-wall kernel of Sec.~\ref{sec:collision-products} from the Fourier modes of the field velocity at complete overlap.
We adopt the free-passage approximation~\cite{Giblin:2010bd} and the subsequent free-field evolution described in Ref.~\cite{Falkowski:2012fb}, interpreting the outgoing waves as propagating scalar quanta~\cite{Strumia:2026uvz}.
Within the local planar approximation and in the relativistic limit, we express the resulting spectrum as the fraction of the total energy per logarithmic energy interval.
The same spectral shape follows from the constituent-particle distribution of an incoming tanh wall in Eqs.~(3.8) and (3.16) of Ref.~\cite{Ghoshal:2026pew}.

\subsection{Wall profile and free-passage solution}
\label{app:kernel-initial-state}

To specify the wall profile, we neglect the small vacuum energy difference that drives bubble expansion and adopt a simple potential with degenerate minima, 
\begin{align}
 V_{\mathrm{deg}}(\phi)&=\frac{\lambda_\phi}{4}\phi^2(\phi-\Delta\phi)^2, \qquad m^2\equiv V_{\mathrm{deg}}''(0)=\frac{\lambda_\phi (\Delta\phi)^2}{2}.
 \label{eq:kernel-profile-potential}
\end{align}
The field difference is $\Delta\phi$, and $\lambda_\phi$ is the dimensionless quartic coupling.
The wall profile is then given by 
\begin{align}
 \phi_B(z)&=\frac{\Delta\phi}{2}\left[1+\tanh(z/\ell_0)\right],
 \qquad \ell_0=\frac{2}{m}. 
\end{align}
The tension of the static bubble wall is 
\begin{align}
 \sigma_0&=\int_{-\infty}^{\infty}dz\,[\partial_z\phi_B(z)]^2
 =\frac{(\Delta\phi)^2}{3\ell_0}.
 \label{eq:kernel-tanh-wall}
\end{align}

For identical head-on walls with boost $\gamma\gg1$, the contracted thickness $\ell=\ell_0/\gamma$ and speed $v=(1-\gamma^{-2})^{1/2}$ give the free-passage solution
\begin{align}
 \phi_{\mathrm{fp}}(\hat t,z)
 =\frac{\Delta\phi}{2}\left[
 \tanh\!\left(\frac{z-v\hat t}{\ell}\right)
 -\tanh\!\left(\frac{z+v\hat t}{\ell}\right)\right].
 \label{eq:kernel-free-passage-profile}
\end{align}
The time $\hat t$ is the local physical time in the center-of-momentum frame of the two walls, with $\hat t=0$ at complete overlap, and $z$ is the physical coordinate along the collision axis.
At overlap, this solution gives the scalar profile in Eq.~(\ref{eq:kernel-initial-kick}).
The kinetic energy per unit transverse area at $\hat t=0$ is
\begin{align}
 \sigma_{\mathrm{coll}}&=\frac12\int dz\, [\partial_{\hat t}\phi_{\mathrm{fp}}(0,z)]^2
 =\frac{2(\Delta\phi)^2v^2}{3\ell}
 =2\gamma\sigma_0\,[1+\mathcal O(\gamma^{-2})]. 
 \label{eq:kernel-initial-energy}
\end{align}
The two outgoing pulses carry equal energy and have the same normalized spectrum.

\subsection{Fourier transform and kernel}
\label{app:kernel-fourier}

The longitudinal Fourier transform of the initial field velocity in Eq.~(\ref{eq:kernel-initial-kick}) is
\begin{align}
 \partial_{\hat t}\widetilde\phi_{\mathrm{fp}}(0,k)&\equiv\int_{-\infty}^{\infty}dz\,e^{-ikz} \partial_{\hat t}\phi_{\mathrm{fp}}(0,z) =-\frac{\pi \Delta\phi v k\ell}{\sinh(\pi k\ell/2)}.
 \label{eq:kernel-kick-fourier}
\end{align}
Parseval's identity gives the energy per unit transverse area, 
\begin{align}
 \sigma_{\mathrm{coll}}&=\frac12\int_{-\infty}^{\infty}\frac{dk}{2\pi}
 |\partial_{\hat t}\widetilde\phi_{\mathrm{fp}}(0,k)|^2. 
 \label{eq:kernel-parseval}
\end{align}
For $k>0$, the energy per logarithmic interval includes both propagation directions, giving the kernel in Eq.~(\ref{eq:kernel-leading-result}), 
\begin{align}
 K^{(\mathrm{LO})}(E;\gamma) &= \frac{1}{\sigma_{\rm coll}} 
 \frac{d\sigma_{\mathrm{coll}}}{d \ln k}
 \nonumber
 \\
 &= \frac{k}{\sigma_{\mathrm{coll}}} \frac{|\partial_{\hat t}\widetilde\phi_{\mathrm{fp}}(0,k)|^2}{2\pi}
 \nonumber\\
 & = \frac{3x}{\pi}\left[\frac{\pi x/2}{\sinh(\pi x/2)}\right]^2, 
 \label{eq:kernel-fourier-energy}
\end{align}
where $x = E/E_\gamma$. 
Here $E=k$ and $E_\gamma=1/\ell$ at leading order. 
Because the kernel depends only on $E/E_\gamma$, it obeys $K^{(\mathrm{LO})}(E;\gamma)=K^{(\mathrm{LO})}(cE;c\gamma)$ for positive $c$ within the relativistic regime.  

For example, the kernel gives the energy-weighted mean
\begin{align}
 \langle E\rangle\equiv\int_0^\infty d\ln E\,E K^{(\mathrm{LO})}(E;\gamma)
 =\frac{18\zeta(3)}{\pi^3}E_\gamma.
 \label{eq:kernel-mean-energy}
\end{align}
Here $\zeta$ is the Riemann zeta function.
Thus $E_\gamma=\gamma/\ell_0=m\gamma/2$ sets the typical energy of the scalar quanta produced in the collision.

\section{Collision-pair statistics and oblique collisions}
\label{app:collision-pairs}

In this Appendix, we derive the energy kernel for collisions with unequal Lorentz boosts and oblique incidence, followed by the collision-pair distribution.

\subsection{Unequal boosts and oblique collisions}
\label{app:kernel-oblique}

Suppose that 
the two walls have bath-frame boosts $\gamma_i$ and directions $\boldsymbol n_i$, with $\boldsymbol n_1\cdot\boldsymbol n_2=\mu\equiv\cos\theta$.
The spacelike normals and their invariant product are
\begin{align}
 s_i^\mu&\equiv(\gamma_i v_i,\gamma_i\boldsymbol n_i),
 \qquad v_i=(1-\gamma_i^{-2})^{1/2}, \qquad \mathcal I_{12}\equiv-s_1\cdot s_2
 =\gamma_1\gamma_2(v_1v_2-\cos\theta).
 \label{eq:kernel-wall-normals}
\end{align}
For $\mathcal I_{12}>1$, the symmetric collision frame has unit time and collision-axis vectors
\begin{align}
 U^\mu&\equiv\frac{s_1^\mu+s_2^\mu}{\sqrt{2(\mathcal I_{12}-1)}}, \qquad Z^\mu\equiv\frac{s_1^\mu-s_2^\mu}{\sqrt{2(\mathcal I_{12}+1)}}.
 \label{eq:kernel-symmetric-basis}
\end{align}
They obey $U^2=-1$, $Z^2=1$, and $U\cdot Z=0$.
Conversely, the normals can be written as
\begin{align}
 s_{1,2}^\mu&=\gamma_{\mathrm s}v_{\mathrm s}U^\mu
 \pm\gamma_{\mathrm s}Z^\mu,
 \qquad v_{\mathrm s}=(1-\gamma_{\mathrm s}^{-2})^{1/2},
 \nonumber\\
 \gamma_{\mathrm s}v_{\mathrm s}&=\sqrt{\frac{\mathcal I_{12}-1}{2}}, \qquad \gamma_{\mathrm s}=\sqrt{\frac{\mathcal I_{12}+1}{2}}.
 \label{eq:kernel-symmetric-gamma}
\end{align}
A Lorentz transformation to the symmetric frame gives $U'^\mu=(1,\boldsymbol0)$ and $Z'^\mu=(0,\boldsymbol n')$, with $|\boldsymbol n'|=1$.
The wall normals are then $s_{1,2}'^\mu=(\gamma_{\mathrm s}v_{\mathrm s},\pm\gamma_{\mathrm s}\boldsymbol n')$, so both walls have the same boost.
We require $\gamma_{\mathrm s}\gg1$ for free passage.
In the bath frame, the temporal components of the wall normals are $s_{1,2}^0=\gamma_{\mathrm s}v_{\mathrm s}U^0\pm\gamma_{\mathrm s}Z^0$. 
We define
\begin{align}
 D_\pm\equiv U^0\pm Z^0>0.
 \label{eq:kernel-doppler-factors}
\end{align}
A massless quantum with longitudinal momentum magnitude $\mathcal{E}$ in the symmetric frame has four-momentum $\mathcal{E}(U'^\mu\pm Z'^\mu)$, which gives $\mathcal{E} (U^\mu \pm Z^\mu)$ in the bath frame with energy $D_\pm \mathcal{E}$.
The outgoing branches carry equal integrated energies in the symmetric frame, and boosting to the bath frame multiplies their energies by $D_\pm$. 
Using $K^{(\mathrm{LO})}$ from Eq.~(\ref{eq:kernel-leading-result}) in the symmetric frame gives the bath-frame kernel 
\begin{align}
 K_{\mathrm{pair}}^{(\mathrm{LO})}(E; \gamma_1, \gamma_2, \mu)
 &=\sum_{\sigma=\pm}\frac{D_\sigma}{D_+ + D_-}
 K^{(\mathrm{LO})}(E/D_\sigma;\gamma_{\mathrm s})
 \nonumber\\
 &=\sum_{\sigma=\pm}\frac{D_\sigma}{D_+ + D_-}
 K^{(\mathrm{LO})}(E;\gamma_{\mathrm s}D_\sigma).
 \label{eq:kernel-oblique-pair}
\end{align}
The pair energy is proportional to $\gamma_1+\gamma_2$, while each kernel is normalized to unit energy fraction.
The two branches therefore enter with weights $D_\pm/(D_++D_-)$. 
For a fixed $E$ in the bath frame, we are interested in the energy in the symmetric frame, $\mathcal{E}_\pm = E/ D_\pm$, for which the kernel is $K^{(\mathrm{LO})}(E/D_\sigma; \gamma_s) = K^{(\mathrm{LO})}(E; \gamma_s D_\sigma)$.

For $\gamma_i\sin(\theta/2)\gg1$, the symmetric-frame boost, transformed widths, and pair kernel reduce to
\begin{align}
 \gamma_{\mathrm s}&\simeq\sqrt{\gamma_1\gamma_2}\sin(\theta/2),
 \nonumber\\
 \gamma_{\mathrm s}D_+&\simeq\gamma_1,\qquad
 \gamma_{\mathrm s}D_-\simeq\gamma_2,
 \nonumber\\
 K_{\mathrm{pair}}^{(\mathrm{LO})}(E)
 &\simeq\frac{\gamma_1K^{(\mathrm{LO})}(E;\gamma_1)
 +\gamma_2K^{(\mathrm{LO})}(E;\gamma_2)}{\gamma_1+\gamma_2}.
 \label{eq:kernel-oblique-leading}
\end{align}
The symmetric-frame angle dependence cancels in the leading energy spectrum, while the outgoing directions $(\boldsymbol U\pm\boldsymbol Z)/D_\pm$ retain it.
Here $\boldsymbol U$ and $\boldsymbol Z$ are the spatial components of the vectors in Eq.~(\ref{eq:kernel-symmetric-basis}).

\subsection{Local collision-pair statistics}
\label{app:pair-statistics}
\label{app:area-pair-factorization}

Next, we consider the statistics for two colliding bubbles, labeled by $i=1,2$, with comoving centers $\boldsymbol x_i$ and outward directions $\boldsymbol n_i$ at contact.
At contact time $\tau$, the two bubbles have comoving radii $r_i=\tau-\tau_{ni}$ and boosts $\gamma_i=\gamma_B(\tau,\tau_{ni})$, as given by Eqs.~(\ref{eq:bubble-radius}) and (\ref{eq:gamma-general}).
The contact point and partner center satisfy $\boldsymbol x=\boldsymbol x_1+\boldsymbol n_1r_1$ and $\boldsymbol x_2=\boldsymbol x-\boldsymbol n_2r_2$.
This can be written as 
\begin{align}
 \boldsymbol x_2=\boldsymbol x_1+\boldsymbol n_1 (\tau - \tau_{n1}) -\boldsymbol n_2 ( \tau - \tau_{n2}). 
\end{align}
At fixed $\tau_{n2}$ and $\boldsymbol n_1$, the partner-center surface moves with velocity $\boldsymbol n_1-\boldsymbol n_2$ as $\tau$ varies. 
Using $|(\boldsymbol n_1-\boldsymbol n_2)\cdot\boldsymbol n_2|=1-\mu$, we obtain the arrival Jacobian at fixed partner birth time, 
\begin{align}
 d^3x_2=r_2^2(1-\mu)\,d\tau\,d\Omega_{\boldsymbol n_2},
 \qquad \mu=\boldsymbol n_1\cdot\boldsymbol n_2.
 \label{eq:pair-arrival-jacobian}
\end{align}
The factor $1-\mu$ weights head-on collisions most heavily and suppresses nearly parallel collisions.

At fixed contact time $\tau$, the candidate rate $\widetilde\Gamma$ in Eq.~(\ref{eq:gammatilde}) gives an incident-area weight proportional to
\begin{align}
 &\widetilde\Gamma(\tau_{n1})r_1^2\,
 \widetilde\Gamma(\tau_{n2})r_2^2(1-\mu)
 \,d\tau_{n1}\,d\tau_{n2}\,d\mu.
 \label{eq:area-pair-birth-weight}
\end{align}
Integrating over $\boldsymbol n_1$ and the partner's azimuth gives $4\pi\times 2\pi$, and a factor $1/2$ counts each pair once.
Multiplying the pair measure by the incoming energy per area $\sigma_0(\gamma_1+\gamma_2)$ and by $K_{\mathrm{pair}}/E$ gives the number injection rate per comoving volume, conformal time, and logarithmic energy interval,
\begin{align}
 \frac{d\widetilde n_\phi}{d\tau}(E)
 &=\frac{4\pi^2\sigma_0 a^2(\tau)P_1(\tau)}{E}
 \int_{\tau_i}^{\tau}d\tau_{n1}\int_{\tau_i}^{\tau}d\tau_{n2}\,
 \widetilde\Gamma(\tau_{n1})r_1^2\widetilde\Gamma(\tau_{n2})r_2^2
 \nonumber\\
 &\quad\times\int_{-1}^{1}d\mu\,(1-\mu)(\gamma_1+\gamma_2)
 K_{\mathrm{pair}}(E\mid\gamma_1,\gamma_2,\mu,\tau).
 \label{eq:pair-injected-spectrum}
\end{align}
The factor $a^2(\tau)$ converts comoving area to physical area.
The single factor $P_1(\tau)$ is the probability that no other bubble reaches the contact point before the selected walls.

At leading order, Eq.~(\ref{eq:kernel-oblique-leading}) gives $(\gamma_1+\gamma_2)K_{\mathrm{pair}}\simeq \gamma_1K(E;\gamma_1)+\gamma_2K(E;\gamma_2)$.
The two terms give equal integrals by exchange symmetry and cancel the factor $1/2$ in the pair count.
The $\mu$ integral gives $\int_{-1}^{1}d\mu\,(1-\mu) =2$. 
The remaining integrals give 
\begin{align}
 \frac{d\widetilde n_\phi}{d\tau}(E)
 &=\frac{16\pi^2\sigma_0 a^2(\tau)P_1(\tau)}{E} 
 \lkk
 \int_{\tau_i}^{\tau}d\tau_{n1}\,
 \widetilde\Gamma(\tau_{n1})r_1^2 \gamma_1 K(E; \gamma_1) \rkk
 \lkk \int_{\tau_i}^{\tau}d\tau_{n2}\, \widetilde\Gamma(\tau_{n2})r_2^2 \rkk, 
 \nonumber\\
 &= \frac{4\pi \sigma_0 a^2(\tau)P_1(\tau)I_1'(\tau)}{E}
\int_{\tau_i}^{\tau}d\tau_n\,\widetilde\Gamma(\tau_n)
 r_B^2(\tau;\tau_n)\gamma_B(\tau,\tau_n)
 K\!\left(E;\gamma_B(\tau,\tau_n)\right).
 \label{eq:pair-injected-leading}
\end{align}
where we used $\int_{\tau_i}^{\tau}d\tau_{n2}\,\widetilde\Gamma(\tau_{n2})r_2^2=I_1'(\tau)/(4\pi)$. 
Thus the rate reduces to Eq.~(\ref{eq:scalar-injection-rate}).

\bibliography{ref}

\end{document}